\documentclass[journal]{IEEEtran}

\usepackage{amsmath,amssymb,amsthm}
\usepackage{booktabs}
\usepackage{array}
\usepackage{makecell}
\usepackage{multirow}
\usepackage{pifont}
\usepackage{cite}
\usepackage{microtype}
\usepackage{placeins,stfloats}
\usepackage{longtable}
\usepackage{xcolor,graphicx}
\usepackage{accsupp}
\usepackage[colorlinks=true, allcolors=blue]{hyperref}
\hypersetup{
  pdftitle={Quantum Information Advantage in Store-and-Query Problems on Superconducting Quantum Processors},
  pdfauthor={Burhan G\"ulbahar}
}
\makeatletter
\@ifpackageloaded{cite}{%
  \def\@cite#1#2{\leavevmode \cite@adjust
    \citeleft{\if@tempswa\@safe@activesfalse{#2},\nobreak\ \fi #1%
    \spacefactor\@m}\citeright
    \@restore@auxhandle}%
}{%
  \def\@cite#1#2{[{\if@tempswa #2,\nobreak\ \fi #1}]}%
}
\makeatother

\renewcommand{\dbltopfraction}{0.50}

\newcommand{\kgdQubits}{12}
\newcommand{\kgdXEB}{0.427}
\newcommand{\kgdXEBse}{0.013}
\newcommand{\kgdEpsFiveSigma}{0.362}
\newcommand{\kgdBits}{62}
\newcommand{\kgdTrials}{10{,}000}
\newcommand{\bobSkelCZTen}{50}
\newcommand{\storDevice}{\texttt{ibm\_boston}}
\newcommand{\storQubits}{10}
\newcommand{\storTimeUs}{16.64}
\newcommand{\storTrials}{97{,}000}
\newcommand{\storLayers}{41}
\newcommand{\storCZCode}{42}
\newcommand{\storCZBob}{23.9}
\newcommand{\storHerAccepted}{47{,}839}
\newcommand{\storHerAlpha}{0.4932}
\newcommand{\storZj}{5.132}
\newcommand{\storHalfLevel}{1.43\times 10^{-7}}
\newcommand{\storHerMean}{0.3313}
\newcommand{\storHerSE}{0.0057}
\newcommand{\storHerBits}{11.84}
\newcommand{\storBareMean}{0.2305}
\newcommand{\storBareSE}{0.0038}
\newcommand{\storBareBits}{6.95}
\newcommand{\gOneAQubits}{8}
\newcommand{\storIITimeUs}{8.32}
\newcommand{\storIITrials}{99{,}000}
\newcommand{\storIIHerAccepted}{62{,}497}
\newcommand{\storIIHerAlpha}{0.6313}
\newcommand{\storIIHerMean}{0.4109}
\newcommand{\storIIHerSE}{0.0051}
\newcommand{\storIIHerBits}{18.16}
\newcommand{\storIIBareMean}{0.3338}
\newcommand{\storIIBareSE}{0.0039}
\newcommand{\storIIBareBits}{13.72}
\newcommand{\gateCheckP}{15}
\newcommand{\gateCheckLead}{1}
\newcommand{\gateMade}{7}
\newcommand{\gatePasses}{4}
\newcommand{\levelsQutritN}{15.85}
\newcommand{\levelsQutritNPlusTwo}{19.02}
\newcommand{\storRegisterQubits}{12}
\newcommand{\storAzumaHerBits}{11.81}
\newcommand{\storIIAzumaHerBits}{18.13}
\newcommand{\kgdMomentOrder}{5}
\newcommand{\kgdOpNorm}{0.011933}
\newcommand{\certZetaOpt}{1.5439}
\newcommand{\certLambdaOpt}{6.91}
\newcommand{\kgdListBits}{278}
\newcommand{\certDevice}{\texttt{ibm\_phoenix}}
\newcommand{\certQubits}{10}
\newcommand{\certCZState}{185}
\newcommand{\certCZBob}{23.9}
\newcommand{\certTrials}{100{,}000}
\newcommand{\certZ}{5}
\newcommand{\certMean}{0.4818}
\newcommand{\certSE}{0.0041}
\newcommand{\certEps}{0.4610}
\newcommand{\certBits}{24.69}
\newcommand{\certBitsCeil}{25}
\newcommand{\certIIDevice}{\texttt{ibm\_boston}}
\newcommand{\certIIQubits}{10}
\newcommand{\certIITrials}{99{,}000}
\newcommand{\certIIMean}{0.4560}
\newcommand{\certIISE}{0.0042}
\newcommand{\certIIEps}{0.4352}
\newcommand{\certIIBits}{22.68}
\newcommand{\certIIBitsCeil}{23}
\newcommand{\certIILowBatchJobs}{10}
\newcommand{\qgQueries}{395{,}000}
\newcommand{\qgCutSumMean}{23.5}
\newcommand{\qgCutSumMax}{25}
\newcommand{\exQubits}{4}
\newcommand{\exRecords}{16}
\newcommand{\exSupport}{8}
\newcommand{\exZ}{9}
\newcommand{\exShare}{0.109}
\newcommand{\exScore}{0.744}
\newcommand{\gfEvalTrials}{4000}
\newcommand{\gfListBitsI}{110}
\newcommand{\gfListBitsII}{103}
\newcommand{\gfListBitsIIIb}{50}
\newcommand{\gfListBitsIIIh}{70}
\newcommand{\gfListBitsIVb}{74}
\newcommand{\gfListBitsIVh}{90}
\newcommand{\gfSparcBitsI}{131.3}
\newcommand{\gfProductBitsI}{130.8}
\newcommand{\gfSparcBitsII}{129.6}
\newcommand{\gfProductBitsII}{124.2}
\newcommand{\gfSketchBitsMinA}{221.5}
\newcommand{\gfSketchBitsMaxA}{249.3}
\newcommand{\gfSketchBitsMinB}{115.4}
\newcommand{\gfSketchBitsMaxB}{204.4}
\newcommand{\gfSparcBitsMinB}{57.8}
\newcommand{\gfSparcBitsMaxB}{114.4}
\newcommand{\gfProductBitsMinB}{54.4}
\newcommand{\gfProductBitsMaxB}{105.7}
\newcommand{\gfReceiverSEMin}{2.8}
\newcommand{\gfReceiverSEMax}{18.8}
\newcommand{\gfSketchOverBestMin}{1.6}
\newcommand{\gfSketchOverBestMax}{2.2}
\newcommand{\gfBestOverCertMin}{5.3}
\newcommand{\gfBestOverCertMax}{7.8}
\newcommand{\gfSparcLoadBases}{16}
\newcommand{\gfSparcLoadFFTs}{272}
\newcommand{\gfPqLoadBlocks}{8}
\newcommand{\gfPqLoadBitsMin}{15}
\newcommand{\gfPqLoadBitsMax}{17}
\newcommand{\gfBestBitsI}{130.8}
\newcommand{\gfBestSEI}{3.4}
\newcommand{\gfBestBitsII}{124.2}
\newcommand{\gfBestSEII}{3.2}
\newcommand{\gfBestBitsIIIb}{54.4}
\newcommand{\gfBestSEIIIb}{3.8}
\newcommand{\gfBestBitsIIIh}{70.1}
\newcommand{\gfBestSEIIIh}{6.9}
\newcommand{\gfBestBitsIVb}{93.4}
\newcommand{\gfBestSEIVb}{5.9}
\newcommand{\gfBestBitsIVh}{105.7}
\newcommand{\gfBestSEIVh}{4.0}
\newcommand{\nmJobs}{25}
\newcommand{\nmPairs}{4}
\newcommand{\nmIdealScore}{\ensuremath{0.80}}
\newcommand{\nmTargetScore}{\ensuremath{0.998}}
\newcommand{\nmCompileFidelity}{\ensuremath{0.803}}
\newcommand{\nmIdealBits}{\ensuremath{51}}
\newcommand{\nmTargetBits}{\ensuremath{69}}
\newcommand{\nmScoreGapMax}{\ensuremath{0.081}}
\newcommand{\nmBitsGapMax}{\ensuremath{5.3}}
\newcommand{\nmScoreRms}{\ensuremath{17}}
\newcommand{\nmArms}{6}
\newcommand{\nmLeadFromIII}{\ensuremath{7}}
\newcommand{\nmLeadFromIV}{\ensuremath{6}}
\newcommand{\nmSweepBitsSEMax}{\ensuremath{0.3}}
\newcommand{\nmBlockUs}{\ensuremath{8.32}}
\newcommand{\nmSweepMaxUs}{\ensuremath{41.6}}
\newcommand{\nmUniformTone}{\ensuremath{298}}
\newcommand{\nmUniformTtwo}{\ensuremath{247}}
\newcommand{\nmUniformCZ}{\ensuremath{1.3}}
\newcommand{\nmLoadingBases}{50}
\newcommand{\nmLoadingTrials}{100{,}000}
\newcommand{\nmLoadingBitsHOneXX}{\ensuremath{9435}}
\newcommand{\nmFidMid}{\ensuremath{0.5}}
\newcommand{\nmFidLow}{\ensuremath{0.1}}
\newcommand{\nmFidBitsMidHOneXX}{\ensuremath{3576}}
\newcommand{\nmFidBitsLowHOneXX}{\ensuremath{96}}
\newcommand{\nmFidNeedHOneXX}{\ensuremath{0.08}}
\newcommand{\nmFidNeedHLastXX}{\ensuremath{0.44}}
\newcommand{\nmProvisionalNote}{}
\newcommand{\sharpBitsI}{27.80}
\newcommand{\sharpBitsII}{25.51}
\newcommand{\sharpBitsIIIb}{7.71}
\newcommand{\sharpBitsIIIh}{13.35}
\newcommand{\sharpBitsIVb}{15.33}
\newcommand{\sharpBitsIVh}{20.46}
\newcommand{\nmTableFigStorage}{\ref{fig:sim_time}}

\newcommand{\E}{\mathbb{E}}
\renewcommand{\Pr}{\operatorname{Pr}}
\newcommand{\XEB}{F_{\mathrm{XEB}}}

\newcommand{\ind}[1]{\mathbf{1}\{#1\}}

\newcommand{\Ftwo}{\mathbb{F}_2}
\newcommand{\leanmark}{\textsuperscript{\ensuremath{\lozenge}}}

\newtheorem{theorem}{Theorem}
\newtheorem{lemma}{Lemma}
\newtheorem{proposition}{Proposition}
\newtheorem{corollary}{Corollary}

\theoremstyle{definition}
\newtheorem{definition}{Definition}
\newtheorem{assumption}{Assumption}
\newtheorem{remark}{Remark}

\newcommand{\rdmLean}{\textcolor{blue}{P1}}
\newcommand{\rdmRelated}{\textcolor{blue}{R5}}
\newcommand{\rdmDisc}{\textcolor{blue}{R6}}

\makeatletter
\DeclareRobustCommand{\capsulecite}{\begingroup\@fileswfalse\cite{gulbahar2026capsule}\endgroup}
\DeclareRobustCommand{\capsulesec}[1]{\begingroup\@fileswfalse\citeleft #1,\nobreak\ \citen{gulbahar2026capsule}\citeright\endgroup}
\makeatother

\begin{document}
\bstctlcite{BSTcontrol}

\title{Quantum~Information~Advantage~in~\mbox{Store-and-Query}\\
Problems on Superconducting Quantum Processors}

\author{Burhan~G\"ulbahar\thanks{B. G\"ulbahar is with the Department of Electrical and Electronics Engineering, \protect\BeginAccSupp{method=hex,unicode,ActualText=00590061015F00610072}Ya\c{s}ar\protect\EndAccSupp{} University, \protect\BeginAccSupp{method=hex,unicode,ActualText=0130007A006D00690072002C}\.{I}zmir,\protect\EndAccSupp{} T\"urkiye (e-mail: burhan.gulbahar@yasar.edu.tr).}}

\markboth{}{}
\maketitle

\begin{abstract}
	\looseness=-1 Store-and-query problems arise when a receiver must keep data until a later input selects the computation. A trapped-ion experiment recently certified quantum information advantage: classical protocols reaching a quantum memory's score provably need more bits than its qubits. We present, to our knowledge, the first quantum information advantage on superconducting IBM processors, certified under trusted isolation and stated loopholes in a proof-of-concept store-and-query task. Its $\certQubits$ qubits amplitude-encode $2^{\certQubits}$ unstructured Gaussian records. A query names a random stabilizer basis; the score rates the records' energy at the reported graph frequency. We prove that a herald set before the query, with acceptance probability $\alpha$, costs the certificate at most $\log_2(1/\alpha)$ bits. Two runs without storage certify $\certBits$ and $\certIIBits$ bits at $\certZ$ standard errors. Two heralded runs certify $\storHerBits$ and $\storIIHerBits$ bits after $\storTimeUs$ and $\storIITimeUs\,\mu\mathrm{s}$, only the second above its $\storRegisterQubits$ stored qubits. A calibration-based noise model deviates from the mean scores by about $\nmScoreRms\%$. A simulated heralded $20$-qubit register would certify $\nmLoadingBitsHOneXX$ and $\nmFidBitsLowHOneXX$ bits at assumed loading fidelities $1$ and $\nmFidLow$. The design points to exponentially larger memory advantages for receivers in massive communication networks if challenges of fault-tolerant hardware, loading, and storage times are solved.
\end{abstract}

\begin{IEEEkeywords}
store-and-query problems, quantum information advantage, event-ready heralding, one-way communication complexity, superconducting quantum processors
\end{IEEEkeywords}

\section{Introduction}\label{sec:intro}

Quantum information advantage, termed quantum information supremacy in~\cite{aaronson2024qubit,kretschmer2025demonstrating}, shows without complexity-theoretic assumptions that a task done with $n$ qubits needs more than $n$ classical bits. A trapped-ion experiment demonstrated this advantage with the distributed linear cross-entropy heavy-output generation (DXHOG) task~\cite{kretschmer2025demonstrating}. Its lowered linear \mbox{cross-entropy} benchmark (XEB) mean $\varepsilon = \kgdEpsFiveSigma$ certifies at least $\kgdBits$ classical bits for a $\kgdQubits$-qubit message.

\begin{figure*}[t]
  \centering
  \makebox[\linewidth][c]{\includegraphics{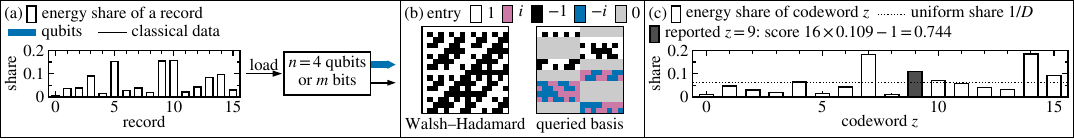}}
  \caption{\looseness=-1 Example of the store-and-query task with $D = \exRecords$ records. (a)~Store, before the time cut: the energy share of each complex Gaussian record; the receiver loads the records into $n = \exQubits$ qubits or keeps $m$ classical bits. (b)~Query, after the time cut: one stabilizer basis, drawn with one codeword per column; the Walsh--Hadamard basis and the queried basis of binary subspace chirps. (c)~Result: the share of the records' energy on each codeword of the queried basis and the uniform share $1/D$ (dotted); a noise-free quantum receiver reports codeword $z$ with a probability equal to its share, and the score is $D$ times that share minus one.}
  \label{fig:motivating}
\end{figure*}
\begin{table*}[t]
	\centering
	\caption{The reference experiment~\cite{kretschmer2025demonstrating} and our four runs: (a)~certified bits against the threshold in qubits, with the bits of the list protocol (information advantage, loopholes in Secs.~\ref{sec:res_t0} and~\ref{sec:res_storage}), (b)~memory of implemented classical receivers at the same score.}
	\label{tab:compare}
	\footnotesize
	\setlength{\tabcolsep}{1.30pt}
	\newsavebox{\comparebox}%
	\begin{lrbox}{\comparebox}
		\begin{tabular}{|l|l|l|l|c|l|l|c|r|l|c|c|c|c|c|}
			\Xhline{0.8pt}
			\multicolumn{10}{|c|}{Setting, trials, and mean score} & \multicolumn{4}{c|}{(a) Information advantage} & (b) Classical receivers \\
			\cline{1-10}\cline{11-14}\cline{15-15}
			\multicolumn{2}{|l|}{Run ID} & Task & Processor & Qubits & Inputs & Query & \makecell{Storage\\$T$ ($\mu\mathrm{s}$)} & Trials & Mean score & \makecell{Herald\\bound} & \makecell{Certified\\bits} & Threshold & List bits & Receiver bits \\
			\Xhline{0.8pt}
			\multicolumn{2}{|l|}{Ref.~\cite{kretschmer2025demonstrating}} & DXHOG & trapped ion & $\kgdQubits$ & true & after & -- & \kgdTrials & $\kgdXEB \pm \kgdXEBse$ & $\times$ & $\kgdBits$ & $\kgdQubits$ & $\kgdListBits$ & -- \\
			\hline
			\multicolumn{15}{|l|}{\textbf{This work} (superconducting processors)} \\
			\hline
			\multicolumn{2}{|l|}{1} & \multirow{6}{*}{DXHOG} & \certDevice & $\certQubits$ & pseudo & \multirow{6}{*}{before} & \multirow{2}{*}{--} & \certTrials & $\certMean \pm \certSE$ & \multirow{6}{*}{\makecell{$\checkmark$\\Thm.~\ref{thm:herald}\\Cor.~\ref{cor:haar_herald}\\Cor.~\ref{cor:bits}}} & $\certBits$ & $\certQubits$ & $\gfListBitsI$ & $\gfBestBitsI \pm \gfBestSEI$ \\
			\cline{1-2}\cline{4-6}\cline{9-10}\cline{12-15}
			\multicolumn{2}{|l|}{2} & & \multirow{5}{*}{\certIIDevice} & $\certIIQubits$ & \multirow{5}{*}{hardware} & & & \certIITrials & $\certIIMean \pm \certIISE$ & & $\certIIBits$ & $\certIIQubits$ & $\gfListBitsII$ & $\gfBestBitsII \pm \gfBestSEII$ \\
			\cline{1-2}\cline{5-5}\cline{8-10}\cline{12-15}
			\multirow{2}{*}{3} & bare & & & $\storQubits$ & & & \multirow{2}{*}{$\storTimeUs$} & \storTrials & $\storBareMean \pm \storBareSE$ & & $\storBareBits$ & $\storQubits$ & $\gfListBitsIIIb$ & $\gfBestBitsIIIb \pm \gfBestSEIIIb$ \\
			\cline{2-2}\cline{5-5}\cline{9-10}\cline{12-15}
			& herald. & & & $\storRegisterQubits$ & & & & \storHerAccepted & $\storHerMean \pm \storHerSE$ & & $\storHerBits$ & $\storQubits$; $\storRegisterQubits$ & $\gfListBitsIIIh$ & $\gfBestBitsIIIh \pm \gfBestSEIIIh$ \\
			\cline{1-2}\cline{5-5}\cline{8-10}\cline{12-15}
			\multirow{2}{*}{4} & bare & & & $\storQubits$ & & & \multirow{2}{*}{$\storIITimeUs$} & \storIITrials & $\storIIBareMean \pm \storIIBareSE$ & & $\storIIBareBits$ & $\storQubits$ & $\gfListBitsIVb$ & $\gfBestBitsIVb \pm \gfBestSEIVb$ \\
			\cline{2-2}\cline{5-5}\cline{9-10}\cline{12-15}
			& herald. & & & $\storRegisterQubits$ & & & & \storIIHerAccepted & $\storIIHerMean \pm \storIIHerSE$ & & $\storIIHerBits$ & $\storQubits$; $\storRegisterQubits$ & $\gfListBitsIVh$ & $\gfBestBitsIVh \pm \gfBestSEIVh$ \\
			\Xhline{0.8pt}
		\end{tabular}
	\end{lrbox}%
	\parbox{\wd\comparebox}{%
		\usebox{\comparebox}\par\smallskip
		\raggedright Herald.: arm heralded by error detection (trials and mean score of the accepted trials), with the threshold also at its $n + 2$ stored qubits. Query: Bob's basis reached the reference processor after the preparation, from control bits preloaded apart from the processor~\cite[p.~4]{kretschmer2025demonstrating}; in this work it is compiled into the circuit before execution. Certified bits of this work: the value before rounding up. List bits of the reference: our evaluation at its lowered score~\cite[p.~4]{kretschmer2025demonstrating}.%
	}%
\end{table*}

\looseness=-1 This article extends the quantum information advantage to receivers with a programmed storage time and realizes it on superconducting processors, each for the first time to our knowledge, and applies it to store-and-query problems. These problems give a receiver its data first and its query late, after the data are gone. Dispersed sensor networks whose neighbor graph is known only after the readings are erased~\cite{gulbahar2026exponential} are instances of the problem when the graph is independent of the readings. In every such problem, a classical receiver reduces to a one-way protocol whose message is its memory, the quantity that an information advantage bounds. Our application is a proof of concept, and we model how storage time and heralding change the advantage. The storage runs keep the register for a time $T$ in an error-detecting code, whose flag, the herald, is read before Bob's measurement (Sec.~\ref{sec:res_storage}). A flagged trial is aborted, that is, discarded. A classical node could discard its unfavorable trials in the same way, so the comparison needs a bound for classical protocols that may abort before the query (Theorem~\ref{thm:herald}). A herald that does not depend on the query and accepts with probability $\alpha$ costs the certificate at most $\log_2(1/\alpha)$ bits before rounding up. The processors couple only neighboring qubits, each register lies on a line of such qubits, and every controlled-$Z$ (CZ) gate of Bob's measurement adds noise. Section~\ref{sec:linecost} bounds from below the number of such gates for a query and gives one gate layout for all queries within twice the largest bound. We know of no extension of the finite-$n$ bound to protocols that may abort. We know of no certificate of this kind on a superconducting processor, or with a storage time and a herald.

\looseness=-1 Fig.~\ref{fig:motivating} shows the store-and-query task of this article for a block of $\exRecords$ records. Fig.~\ref{fig:motivating}(a) shows the store phase: the quantum receiver encodes the records in $\exQubits$ qubits before it knows which basis the query will select. Fig.~\ref{fig:motivating}(b) shows the query phase: the query names one stabilizer basis, and the receiver measures the stored register in that basis. Fig.~\ref{fig:motivating}(c) shows the result: the receiver reports one codeword of the basis, and its score increases with the share of the records' energy on that codeword. Section~\ref{sec:bg_graph} reads the reported codeword as a graph frequency of the records. The stabilizer bases include the Walsh--Hadamard basis and bases that compare records in pairs, a special case of the pair comparisons of Hidden Matching~\cite{baryossef2008exponential}. Their states are the binary subspace chirps~\cite{pllaha2022binary}, which extend the chirp codebooks of random and unsourced multiple access in wireless networks. A query thus asks a question familiar to communication receivers: which codeword of one orthonormal basis of such a codebook carries the energy of the stored records.

We report four experiments, Runs~1 to~4. Runs~1 and~2 have no storage time, as in~\cite{kretschmer2025demonstrating}. Runs~3 and~4 store the register for $\storTimeUs$ and $\storIITimeUs\,\mu\mathrm{s}$. We give for each run the certified lower bound on the classical memory and the memory that implementable classical receivers need for the same score. The bound holds for the mean over uniformly random queries and therefore for every classical receiver that must reach the score on each of them. A receiver that faces one known query, a narrow family of queries, or structured records may need fewer bits (Remark~\ref{rem:strict}) \capsulesec{Sec.~\textcolor{blue}{R7.3}}. We also simulate the runs with a noise model built from the calibration stored with each job, and registers of up to $20$ qubits at assumed loading fidelities (Sec.~\ref{sec:sim}). No simulation enters a certificate. The design and its experimental verification are a step toward receivers that exploit an exponential memory advantage in systems with very many records, such as sensor networks. Practical challenges remain for such receivers: fault-tolerant hardware, gate rates that keep up with the incoming reports, the loading of the records, and storage times far beyond microseconds.

\subsection{Contributions}\label{sec:contributions}
The contributions of this work are summarized as follows.
\begin{itemize}
  \item \textit{Store-and-query problems as one-way communication:} Every classical node of the store-and-query class is a one-way protocol with shared random bits, whose message is its memory at the time cut, as in~\cite{kretschmer2025demonstrating}, and may abort before the query (Definition~\ref{def:storequery}, Lemma~\ref{lem:storequery}). Quantum and classical nodes are compared by the memory that reaches the same mean score (Corollary~\ref{cor:bits}).
  \item \looseness=-1 \textit{Quantum information advantage certificates under trusted isolation on IBM superconducting processors:} Table~\ref{tab:compare} lists the runs. Runs~1 and~2 certify {\certBits} and {\certIIBits} bits against {\certQubits} qubits without storage (Sec.~\ref{sec:res_t0}). Runs~3 and~4 certify {\storHerBits} and {\storIIHerBits} bits after heralded storage of $\storTimeUs$ and $\storIITimeUs\,\mu\mathrm{s}$, above the bare arms (Sec.~\ref{sec:res_storage}). Run~4 exceeds $n + 2$; Run~3 exceeds $n$ nominally (Sec.~\ref{sec:limits}). Both claims hold up to the loopholes there.
  \item \textit{A memory bound for classical protocols that may abort:} A herald set before the query costs the certificate at most $\log_2(1/\alpha)$ bits before rounding up (Theorem~\ref{thm:herald}, Corollaries~\ref{cor:haar_herald} and~\ref{cor:bits}). The tail bound of~\cite{kretschmer2025demonstrating} also holds with a sharper constant, with which the same data would certify more bits (Appendix).
  \item \textit{Circuit cost of stabilizer measurements on a qubit line:} Bob's line circuits need at least the cut ranks of the query graph in CZ gates, and one fixed layout serves all queries within twice the largest bound (Sec.~\ref{sec:linecost}) \capsulesec{Sec.~\textcolor{blue}{P4}}. The iceberg herald~\cite{self2024protecting} has a noise-model bound that the runs do not test \capsulesec{Secs.~\textcolor{blue}{P5.1.1} and~\textcolor{blue}{P5.2.1}}.
  \item \textit{Simulations up to 20 qubits:} A device noise model built from stored calibrations deviates from the measured scores by $\nmScoreRms\%$ (root mean square) (Sec.~\ref{sec:sim}). A heralded register of $20$ data qubits would certify $\nmLoadingBitsHOneXX$ and $\nmFidBitsLowHOneXX$ bits under the mean noise of Run~4 at assumed loading fidelities $1$ and $\nmFidLow$ (Sec.~\ref{sec:sim_larger}). The better of two implemented classical receivers, a sparse-regression-code (SPARC) encoder~\cite{venkataramanan2014lossy} and a product quantizer, needs $\gfBestBitsI \pm \gfBestSEI$ and $\gfBestBitsII \pm \gfBestSEII$ bits at the lowered scores of Runs~1 and~2 (Table~\ref{tab:compare}).
\end{itemize}

\subsection{Related works}\label{sec:intro_related}
Information advantage~\cite{kretschmer2025demonstrating,anselm2026optimal}, memory and streaming advantages for classical data~\cite{montanaro2019quantum,zhao2026exponential}, memory-advantage experiments~\cite{ding2024quantum,kannan2026exponential}, quantum sensor networks~\cite{zhang2021distributed,stas2026entanglement}, and graph states~\cite{vandennest2004graphical,hein2004multiparty} are reviewed in~\capsulesec{Sec.~\rdmRelated}. We know of no certified separation for unstructured classical records stored across a time cut and queried in a stabilizer basis, late under trusted isolation, on a superconducting processor.

\begin{table}[!t]
\centering
\caption{Main symbols and meanings, in order of first appearance.}
\label{tab:symbols}
\footnotesize
\setlength{\tabcolsep}{2.5pt}
\renewcommand{\arraystretch}{1.02}
\begin{tabular}{|l|l|l|l|}
\hline
Symbol & Meaning & Symbol & Meaning \\ \hline
$\alpha$ & Acceptance probability & $p_{\mathrm{tail}}(u)$ & Tail function \\ \hline
$n$ & Number of qubits & $K$ & Message count \\ \hline
$\varepsilon$ & Lowered score of a run & $\Phi(K)$ & Union-bound envelope \\ \hline
$T$ & Storage time & $B(\xi)$ & Upper bound of $\Phi(2^\xi)$ \\ \hline
$x$ & Alice's data & $h(x,r)$ & Herald bit \\ \hline
$y$ & Bob's query & $F_h$ & Heralded expected score \\ \hline
$m$ & Message length in bits & $C$ & Clifford unitary \\ \hline
$j$ & Message of $m$ bits & $U_y$ & Clifford unitary of $y$ \\ \hline
$r$ & Public random string & $M_{\mathrm{B}}$ & Bob's circuit on the line \\ \hline
$r_B$ & Private random string & $E_k$ & Cut entanglement entropy \\ \hline
$a$ & Alice's message map & $|\mathsf{G}\rangle$ & Graph state of $\mathsf{G}$ \\ \hline
$b$ & Bob's decoding map & $\mathsf{G}$ & Query graph \\ \hline
$D$ & Dimension, $D := 2^n$ & $\mathsf{A}$ & Adjacency matrix of $\mathsf{G}$ \\ \hline
$s(x,y,z)$ & Score of a trial & $|\psi_x\rangle$ & Haar-random state of $x$ \\ \hline
$z$ & Bob's $n$-bit answer & $\mathcal{C}_n$ & $n$-qubit Clifford group \\ \hline
$r_0$ & Lower bound of the score & $\bar{s}$ & Sample mean score \\ \hline
$X_{j,r}(x)$ & Mean score over queries & $m_{\mathrm{cert}}$ & Certified bits \\ \hline
\end{tabular}
\end{table}
\begin{figure*}[t]
  \centering
  \makebox[\linewidth][c]{\includegraphics{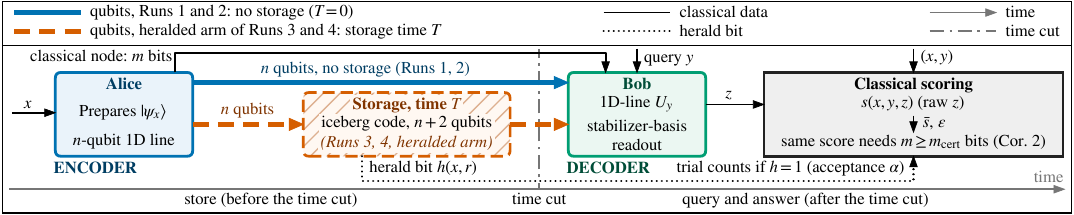}}
  \caption{\looseness=-1 One trial of the one-way protocol (time runs from left to right). Thick lines carry qubits and thin lines classical data. Alice prepares the register on a line of $n$ qubits. It passes the time cut without storage (solid path, Runs~1 and~2) or stored for a time $T$ in the iceberg code (dashed path, heralded arms of Runs~3 and~4). Bob measures in the stabilizer basis of his query $y$, compiled into the circuit beforehand (Remark~\ref{rem:strict}). A classical node keeps $m$ bits across the cut instead (top path).}
  \label{fig:arch}
\end{figure*}
\subsection{Organization and notation}\label{sec:org_notation}
\looseness=-1 Section~\ref{sec:background} explains the ideas and the terms of the bounds in plain words. Section~\ref{sec:sysmodel} introduces an example, the task, and the classical competitor. Sections~\ref{sec:herald} and~\ref{sec:meth_bob} derive the classical memory bound for an event-ready herald and give the graph form of the queries with the cost of Bob's line circuits. Sections~\ref{sec:results} to~\ref{sec:limits} present the four runs, the simulations, and the limitations. The Appendix states how a certificate is computed. Table~\ref{tab:symbols} lists the main symbols and their meanings in order of first appearance. The prefixes R and P identify numbered items of the capsule's guide and of its Lean-based proofs document~\capsulecite, and the notation is in \capsulesec{Sec.~\textcolor{blue}{R13}}. The special terms are listed with their meanings in~\capsulesec{Sec.~\textcolor{blue}{R15}}.

Each theorem, lemma, proposition, and corollary of this article has a counterpart formally verified in Lean~4 with the Mathlib library~\cite{mathlib2020lean}, marked~\leanmark, whose status, coverage, and differences are listed in \capsulesec{Sec.~\rdmLean}.

\section{Background: One-Way Communication and Stabilizer Circuits}\label{sec:background}
This section explains the ideas and the terms that Secs.~\ref{sec:sysmodel}--\ref{sec:results} use. Sections~\ref{sec:bg_message} and~\ref{sec:bg_bound} treat the memory of a node as a message and the proof of a memory bound, and Secs.~\ref{sec:bg_gates} and~\ref{sec:bg_graph} treat Bob's measurement.

\subsection{A memory is a message through time}\label{sec:bg_message}
A store-and-query node works in two stages (Fig.~\ref{fig:arch}; Definition~\ref{def:storequery} of Sec.~\ref{sec:sysmodel}). The \emph{encoder}, Alice, sees the data $x$ and fills a memory before the time cut. The \emph{decoder}, Bob, receives the query $y$ after the cut and answers from the memory and the query, without the data~\cite[Fig.~1]{kretschmer2025demonstrating}. The memory is thus a message that Alice sends to Bob through time, and Bob sends nothing back. The theory of communication complexity calls this a \emph{one-way protocol}~\cite[p.~2]{kretschmer2025demonstrating}, and Lemma~\ref{lem:storequery} of Sec.~\ref{sec:sysmodel} shows that every classical node is one. A classical node keeps $m$ bits, so its message $j$ takes one of $2^m$ values. Alice and Bob may use random bits that do not depend on the data or on the query. They share the \emph{public random string} $r$, and Bob alone holds the \emph{private random string} $r_B$~\cite[cf.\ Sec.~1]{baryossef2008exponential}. Alice's rule $j = a(x,r)$ is the \emph{message map}, and Bob's rule $b$ is the \emph{decoding map} or \emph{decoder}~\cite[cf.\ p.~14]{baryossef2008exponential}.

The task of this article draws the data as a \emph{Haar-random state}~\cite[App.~D]{kretschmer2025demonstrating}, a unit vector of $D = 2^n$ complex entries whose direction is uniformly random. \emph{Amplitude encoding} stores these entries as the amplitudes of $n$ qubits. A \emph{score function} $s(x,y,z) \ge r_0$ rates the answer $z$. The task uses the score of~\cite[p.~10]{kretschmer2025demonstrating}: $D$ times the probability with which these qubits, measured without noise as the query asks, return $z$, minus one, so that $r_0 = -1$ (Eq.~\eqref{eq:score} of Sec.~\ref{sec:sysmodel}). A \emph{certificate} is a statement of one kind: every classical one-way protocol whose mean score reaches a level $\varepsilon$ needs at least a stated number of bits, the \emph{certified bits}~\cite[cf.~Theorem~1]{kretschmer2025demonstrating}. A quantum register with fewer qubits that reaches this score shows an information advantage. The level $\varepsilon$ of a run is its \emph{lowered score}, the mean score of its trials less a few standard errors (SEs)~\cite[p.~4]{kretschmer2025demonstrating}. A \emph{loophole} is an assumption of the certificate that the run does not enforce, in the sense of the loopholes of Bell tests~\cite[p.~682]{hensen2015loophole}.

\subsection{How a memory bound is proved}\label{sec:bg_bound}
The bound of Sec.~\ref{sec:herald} extends the bound of the reference experiment~\cite[Theorem~3 and Lemma~2]{kretschmer2025demonstrating} and has three steps. The first step counts Bob's private string as part of the public string. The decoder is then \emph{deterministic}~\cite[cf.\ App.~E.1]{kretschmer2025demonstrating}: the message, the query, and the public string determine its answer. The step fixes one message $j$ and one string $r$, so Bob's answers depend on the query alone. The mean score over the queries, $X_{j,r}(x)$, depends on the data alone. The bound requires the probability that it reaches $u$ to fall fast as $u$ grows. A function $p_{\mathrm{tail}}(u)$ that bounds this probability, \eqref{eq:bg_tail} below, is a \emph{tail bound} or \emph{tail function}~\cite[App.~E.2, Eq.~(S3)]{kretschmer2025demonstrating} (Assumption~\ref{assump:tail}). It is \emph{uniform} when one function serves every $j$ and $r$, and \emph{integrable} when its integral is finite.

\looseness=-1 The second step lets Alice choose the best of her $2^m$ messages after she sees $x$. The \emph{union bound} says that the probability of at least one of $K$ events is at most the sum of their probabilities. The best of the $K = 2^m$ messages reaches $u$ with probability at most $K p_{\mathrm{tail}}(u)$, \eqref{eq:bg_union}. The three inequalities are
\begin{gather}
  \Pr_x\bigl[X_{j,r}(x) \ge u\bigr] \le p_{\mathrm{tail}}(u), \label{eq:bg_tail}\\
  \Pr_x\bigl[\max\nolimits_{j} X_{j,r}(x) \ge u\bigr] \le 2^m p_{\mathrm{tail}}(u), \label{eq:bg_union}\\
  \E_x\bigl[\max\nolimits_{j} X_{j,r}(x)\bigr] \le t + 2^m\! \int_t^{\infty}\! p_{\mathrm{tail}}(u)\,\mathrm{d}u. \label{eq:bg_mean}
\end{gather}
\eqref{eq:bg_mean} bounds the mean score of the best message for every threshold $t \ge r_0$ and follows by integrating~\eqref{eq:bg_union} above $t$. The smallest right side of~\eqref{eq:bg_mean} over all $t$ is the \emph{union-bound envelope} $\Phi(K)$ at $K = 2^m$~\cite[cf.\ Lemma~2]{kretschmer2025demonstrating}, as required for~\eqref{eq:phi} in Sec.~\ref{sec:herald}. The third step inverts the bound: a score above the envelope at $K = 2^m$ needs more than $m$ bits. Every function $B(\xi) \ge \Phi(2^{\xi})$ of a real length $\xi$ in bits may replace the envelope in the statements. The \emph{continuous generalized inverse}~\cite[cf.\ Definition~1]{embrechts2013note} of such a function $B$ is the infimum of the lengths $\xi$ with $B(\xi) \ge \varepsilon$, as required for~\eqref{eq:continv} in Corollary~\ref{cor:bits}: no shorter message reaches the score $\varepsilon$ \capsulesec{Secs.~\textcolor{blue}{P3.1} and~\textcolor{blue}{P3.2}}.

A \emph{heralded} protocol may abort a trial: it sets a \emph{herald bit} $h$~\cite[cf.\ Fig.~1(a)]{hensen2015loophole} and counts a trial only when $h = 1$. Its \emph{heralded score} $F_h$ is the mean score of the accepted trials, and its \emph{acceptance probability} $\alpha$ is their share. A protocol that keeps only wanted trials is said to \emph{post-select}, and post-selection can cheat~\cite[cf.\ p.~682]{hensen2015loophole}. The herald must therefore be \emph{event-ready}~\cite[cf.\ pp.~4287--4288]{zukowski1993event}, which means that it is set before the query is known (Definition~\ref{def:herald}). The accepted trials are a share $\alpha$ of all trials, so an event-ready herald raises the last term of~\eqref{eq:bg_mean} by at most the factor $1/\alpha$:
\begin{equation}\label{eq:bg_herald}
  F_h \le t + \frac{2^m}{\alpha} \int_t^{\infty}\! p_{\mathrm{tail}}(u)\,\mathrm{d}u .
\end{equation}
The herald thus counts in the bound as at most $1/\alpha$ times more messages, or $\log_2(1/\alpha)$ more bits.

\looseness=-1 The runs cannot prove that nothing before the time cut or herald readout depends on Bob's query, his measurement \emph{setting}. They assume it, and this assumption is \emph{trusted isolation} (Remark~\ref{rem:strict}) \capsulesec{Sec.~\textcolor{blue}{R6.2}}. The gap left open is the \emph{setting-independence loophole}~\cite[p.~5]{kretschmer2025demonstrating}. A test of \emph{marginal independence} checks whether every query is accepted equally often.

The \emph{radial lift} carries a bound for Gaussian vectors over to the Haar-random states of the task (Corollary~\ref{cor:haar_herald}), as~\cite[\mbox{Proposition}~1]{kretschmer2025demonstrating} does for protocols without aborts \capsulesec{Sec.~\textcolor{blue}{P2.1}}. A complex Gaussian vector $\mathcal{CN}(0, D^{-1} I_D)$ is a Haar-random direction times an independent radius $R_{\mathrm{rad}}$ whose square has mean one~\cite[p.~6]{harrow2013church}. The \emph{induced protocol} runs a given protocol on this direction, and the \emph{radially scaled score} $s_G$, the score of the task at the Gaussian vector, obeys $s_G + 1 = R_{\mathrm{rad}}^2 (s + 1)$~\cite[App.~E.3]{kretschmer2025demonstrating}. Both scores therefore have the same mean over the accepted trials.

A map is \emph{measurable}, or \emph{jointly measurable} in several arguments, when the events that it defines have probabilities.

\subsection{Stabilizer bases and entanglement across a cut}\label{sec:bg_gates}\label{sec:bg_stab}
Section~\ref{sec:meth_bob} describes Bob's measurement and its gate count in the terms of this part. A register of $n$ qubits has $2^n$ basis states $|z\rangle$, one for each $n$-bit string $z$. These states form the \emph{computational basis}, and a readout of the register returns one string $z$~\cite[cf.\ Sec.~2.2]{baryossef2008exponential}. The \emph{Pauli operators} of one qubit are $I$, $X$, $Y$, and $Z$~\cite[Sec.~II]{aaronson2004improved}: $X$ flips the bit, $Z$ changes the sign of $|1\rangle$, and $Y$ does both, up to a factor $i$. A Pauli operator of $n$ qubits is a product of one such factor for each qubit, and $X_q$ and $Z_q$ act on qubit $q$ alone. Sums of bit vectors are taken modulo~$2$, that is, in the field $\Ftwo$ of the bits $0$ and $1$. The \emph{$\Ftwo$-rank} of a binary matrix is its rank in this arithmetic.

A \emph{Clifford unitary} $C$ maps every Pauli operator $P$ to $CPC^{\dagger}$, again a Pauli up to sign~\cite[Eq.~(45)]{hein2006entanglement}. The Hadamard ($H$), phase ($S$), and CZ gates are Clifford, and their circuits give all Clifford unitaries up to a phase~\cite[Sec.~2.2.3]{hein2006entanglement}. The \emph{CZ gate} changes the sign of $|11\rangle$ only~\cite[Eq.~(22)]{hein2006entanglement}.

A readout is always in the computational basis, so Bob measures in another basis with a circuit before the readout. His query names a Clifford unitary $U_y$, and a \emph{Clifford measurement} applies it and reads out every qubit~\cite[p.~3]{kretschmer2025demonstrating}. The runs place each register on a line of neighboring qubits, so Bob's circuit $M_{\mathrm{B}}$ uses one-qubit Clifford gates and CZ gates between neighbors on a line. It has no extra qubit and no readout before its end.

A Pauli operator $P$ \emph{stabilizes} a state $|\psi\rangle$ when $P|\psi\rangle = |\psi\rangle$~\cite[Sec.~II]{aaronson2004improved}. A \emph{stabilizer state} is a state that $n$ commuting and independent Pauli operators with signs~$\pm 1$ stabilize, and these $n$ \emph{generators} determine the state up to a global phase~\cite[Sec.~II.A]{vandennest2004graphical}. Every state $C|0\dots 0\rangle$ with a Clifford unitary $C$ is a stabilizer state, and the states $C|z\rangle$ over all $z$ form a \emph{stabilizer basis}, in which Bob measures~\cite[App.~H.3]{kretschmer2025demonstrating}.

\emph{Cut}~$k$ divides the line between the qubits $0,\dots,k$ and the others; it is not the time cut. The \emph{cut entanglement entropy} $E_k$ counts, in bits, the entanglement of a stabilizer state between the two sides of cut~$k$~\cite[cf.\ Sec.~III.B]{hein2004multiparty}. A computational basis state has none. Bob's circuit turns every state of his basis into a computational basis state and must therefore remove this entanglement \capsulesec{Sec.~\textcolor{blue}{P4.2.1}}. A gate on one side of a cut does not change $E_k$, and a CZ gate across the cut changes it by at most one. Bob's circuit thus needs at least $E_k$ CZ gates across cut~$k$ (Sec.~\ref{sec:linecost}) \capsulesec{Sec.~\textcolor{blue}{P4.2}}.

\subsection{Graph states and graph frequencies}\label{sec:bg_graph}
\looseness=-1 Equation~\eqref{eq:graphform} and Proposition~\ref{prop:gfscore} describe Bob's basis by the graphs of this part. A \emph{graph state} $|\mathsf{G}\rangle$ belongs to a graph $\mathsf{G}$ whose vertices are the $n$ qubits: every qubit starts in the state $(|0\rangle + |1\rangle)/\sqrt{2}$, and a CZ gate acts on every edge~\cite[Eqs.~(9) and~(10)]{hein2004multiparty}.
The $2^n$ states $Z^{w}|\mathsf{G}\rangle$, one for each string $w \in \{0,1\}^n$, with $Z^{w}$ the product of the $Z_q$ with $w_q = 1$, form the \emph{graph-state basis}~\cite[Proposition~3]{hein2006entanglement}. Every stabilizer state is a graph state up to one-qubit Clifford gates~\cite[Theorem~1]{vandennest2004graphical}, so every query has a \emph{query graph} for its basis, Eq.~\eqref{eq:graphform}. The \emph{adjacency matrix} $\mathsf{A}$ of the graph has the entry $1$ where an edge joins two qubits~\cite[Sec.~II.A]{vandennest2004graphical}. The entanglement of a graph state across a cut is the \emph{cut rank}, the $\Ftwo$-rank of the block of $\mathsf{A}$ that joins the two sides~\cite[Proposition~3 and Eq.~(43)]{hein2004multiparty}.

\looseness=-1 The graph form also gives the score a meaning in graph signal processing. A graph Laplacian is a matrix of a graph whose eigenvectors serve as its Fourier basis and whose eigenvalues are the graph frequencies~\cite{gulbahar2026exponential,shuman2013emerging}. Proposition~\ref{prop:gfscore} builds a matrix of a similar form for every query, on a second graph whose vertices are the $D$ record indices and not the $n$ qubits. The matrix is a \emph{weighted graph Laplacian}~\cite[cf.\ Sec.~II-B]{shuman2013emerging}, a degree matrix minus a weight matrix, with a phase factor $\omega$ of modulus one on every edge, plus a diagonal matrix with nonnegative entries, the \emph{diagonal potential}. An edge of weight $W > 0$ between the vertices $v$ and $v'$ adds $W\,|f_v - \omega f_{v'}|^2$ to its quadratic form at a vector $f$, which is thus nonnegative, and for $\omega = 1$ its edge terms are small when $f$ varies little along the edges, as at a low frequency. The matrix of Proposition~\ref{prop:gfscore} is a weighted sum of terms $I - g_q$ of this form: $g_q$ swaps pairs of record indices with such a factor (edges of weight one) or acts diagonally by signs (a potential). Its eigenvectors are the states of Bob's basis. Bob's measurement therefore reports one graph frequency of the stored records. The score of the task is then $D$ times the share of the records' energy at that frequency, minus one, as required for~\eqref{eq:gfscore} in Proposition~\ref{prop:gfscore} \capsulesec{Sec.~\textcolor{blue}{R7.1}}.

\section{System model and protocol}\label{sec:sysmodel}
This section defines the store-and-query problem (Definition~\ref{def:storequery}) with its score~\eqref{eq:score} and shows that every classical node is a one-way protocol (Lemma~\ref{lem:storequery}), which Sec.~\ref{sec:herald} bounds.

\emph{Example.} Fig.~\ref{fig:motivating} draws one trial of the task with $n = \exQubits$ qubits. The energy shares of the $D = \exRecords$ records in Fig.~\ref{fig:motivating}(a) are the squared amplitudes of the stored state. Each queried codeword of Fig.~\ref{fig:motivating}(b) is nonzero on $\exSupport$ records, with entries $\pm 1$ and $\pm i$ up to a common factor. The reported codeword $z = \exZ$ of Fig.~\ref{fig:motivating}(c) carries the share $\exShare$ of the records' energy, so the trial scores $\exRecords \times \exShare - 1 = \exScore$ by~\eqref{eq:score}. The late-graph receivers of~\cite{gulbahar2026exponential} receive their query, a graph, after the readings are erased, and their test compares fused signs along its edges. Their problem is a store-and-query problem when the graph is independent of the readings. The runs realize no such receiver.

\looseness=-1 \emph{Task and score.} A register of $n$ qubits carries the message of each trial across a time cut (Fig.~\ref{fig:arch}), from a preparation stage (Alice, the encoder) to a measurement stage (Bob, the decoder). Alice receives a classical description $x \in \Omega_X$ of a Haar-random $n$-qubit pure state $|\psi_x\rangle \in (\mathbb{C}^2)^{\otimes n}$ of dimension $D := 2^n$, drawn from a probability measure $\mu_X$. The description identifies the state \capsulesec{Sec.~\textcolor{blue}{P2}}. Bob receives, independently of $x$, a query $y \in \Omega_Y$, drawn from a probability measure $\mu_Y$, that names a uniformly random stabilizer basis, given by an $n$-qubit Clifford unitary $U_y \in \mathcal{C}_n$. A node thus cannot prepare for the query, and a classical node that must reach the score on every query needs at least the memory that the bound gives for a random one. He measures in this basis $\{U_y^\dagger |z\rangle : z \in \{0,1\}^n\}$ and outputs a bitstring $z$. The trial receives the linear XEB score~\cite[p.~10]{kretschmer2025demonstrating}
\begin{equation}\label{eq:score}
  s(x,y,z) := 2^n \bigl|\langle z | U_y | \psi_x \rangle\bigr|^2 - 1 \;\ge\; r_0 := -1,
\end{equation}
and the expected score of a protocol is $\XEB := \E_{x,y,z}[s(x,y,z)]$. The score depends on the query only through the basis vector $U_y^\dagger |z\rangle$ that the answer names. We form the sample mean $\bar{s}$ and its SE from the single-trial scores of a batch of trials.
The task is one member of the following class, each with its own data $x$, queries $y$, answers $z$ and score $s$.
\begin{definition}[Store-and-query problem]\label{def:storequery}
A \emph{store-and-query problem} gives a node its data $x$ before a time cut and a query $y$ after the cut, with $y$ independent of $x$. The node cannot read $x$ after the time cut, so it keeps a memory across the cut. The node outputs an answer $z$ after the time cut, and a score $s(x,y,z)$ rates the answer. A classical node keeps at most $m$ bits that depend on $x$, and random bits independent of $(x,y)$ cost it nothing. A quantum node keeps a register of $n$ qubits.
\end{definition}

\looseness=-1 \emph{Classical competitor.} A classical protocol sends an $m$-bit message $j = a(x,r) \in \{1,\dots,2^m\}$ across the time cut. Alice computes it from $x$ and a shared public random string $r \in \Omega_R$ (law $\mu_R$) independent of $(x,y)$. Bob outputs $z = b(j,y,r,r_B)$ with a private random string $r_B$ \capsulesec{Sec.~\textcolor{blue}{P2}}.

\looseness=-1 \emph{Heralded protocols.} A heralded protocol (Sec.~\ref{sec:bg_bound}) sets its herald bit as a function $h(x,r)$ of Alice's input and the public random string and aborts the trial when $h = 0$. The herald does not depend on Bob's query $y$ and is therefore event-ready (Definition~\ref{def:herald}).
The next lemma shows that a classical node of a store-and-query problem is such a protocol. The memory that the node keeps across the time cut is the message, as in the storage analogy of~\cite[p.~2]{kretschmer2025demonstrating} and the reduction of~\cite[Sec.~1.2]{anselm2026optimal}. Its proof adapts the reduction of~\cite[Theorem~4]{gulbahar2026exponential}.
\begin{lemma}[Classical nodes as one-way protocols\leanmark]\label{lem:storequery}
Let a classical node of a store-and-query problem (Definition~\ref{def:storequery}), described by measurable maps, keep at most $m$ bits across the time cut besides its random bits, and let these random bits be independent of $(x,y)$. The node then defines an $m$-bit one-way protocol \capsulesec{Sec.~\textcolor{blue}{P2}} on the data, the queries and the answers of the problem, with the same joint law of $(x,y,z)$. The protocol has the same expected score $\XEB$ whenever this expectation exists. Suppose further that the node may abort a trial before the query, using only its data, its memory and its random bits, and that it accepts with positive probability. The node then defines an $m$-bit event-ready heralded protocol of the form of Definition~\ref{def:herald} on the same data, queries and answers, with the same acceptance probability. Its decoder returns the answers of the problem. The heralded score of this protocol is that of the node whenever this score exists.
\end{lemma}
\begin{proof}
\looseness=-1 Alice sends an index for the node's memory at the cut, which takes at most $2^m$ values, and the herald bit $h(x,r)$ of Definition~\ref{def:herald} copies the node's pre-query acceptance decision. Bob recovers that memory and runs the node on $y$ with the same random bits. Outputs and accepted trials thus agree on every trial, which preserves the joint law, the acceptance probability, and the scores~\capsulesec{Sec.~\textcolor{blue}{P2.2}}.
\end{proof}

\emph{Graph-frequency reading.} The processor runs use a graph-frequency reading of the score~\eqref{eq:score} on the $D$ record indices (Proposition~\ref{prop:gfscore} in Sec.~\ref{sec:meth_bob}). The reading rewrites Eq.~\eqref{eq:score} and is not a second score.
\looseness=-1 Fig.~\ref{fig:arch} shows the store phase, in which synthetic records of $2^n$ complex Gaussian samples~\cite{kretschmer2025demonstrating} become $n = \certQubits$ qubits by amplitude encoding, or $m$ bits for a classical competitor. The herald bit of the heralded arms of Runs~3 and~4 is read before Bob's part (dashed path of Fig.~\ref{fig:arch}) and has the form $h(x,r)$ under the trusted isolation of Remark~\ref{rem:strict}. Section~\ref{sec:herald} derives the classical memory bound for protocols with such a herald.

\section{Event-ready heralding and memory bounds}\label{sec:herald}\label{sec:meth_herald}\label{sec:methods}
\looseness=-1 Theorem~\ref{thm:herald} bounds, under Assumption~\ref{assump:tail}, the score of every $m$-bit classical protocol with an event-ready herald of acceptance probability $\alpha>0$. Corollary~\ref{cor:haar_herald} obtains the same bound for Haar inputs, and Corollary~\ref{cor:bits} turns it into a lower bound on $m$. The runs evaluate these results with the exact finite-$n$ bound of~\cite[App.~G]{kretschmer2025demonstrating}, which the Appendix states.

\subsection{Classical messages and event-ready protocols}
\looseness=-1 This subsection sets up Theorem~\ref{thm:herald}: the tail bound of Assumption~\ref{assump:tail}, the envelope~\eqref{eq:phi}, and Definition~\ref{def:herald}. The mean score over the queries at fixed $r$ and $j$ is
\begin{equation}\label{eq:xjr}
  X_{j,r}(x) := \E_y\bigl[s(x,y,b(j,y,r))\bigr].
\end{equation}
The sum $X_{j,r}(x) + 1$ is, for the score~\eqref{eq:score}, $2^n$ times the quadratic form in the data state of~\cite[App.~E.1, Eqs.~(S1) and~(S2)]{kretschmer2025demonstrating}. The following assumption bounds the tail of $X_{j,r}$, the probability over the data $x$ that it reaches a level $u$. Theorem~\ref{thm:herald} and Corollary~\ref{cor:haar_herald} rest on it, and assumption~(a) of Sec.~\ref{sec:res_t0} names it for the runs.
\begin{assumption}[Uniform integrable tail bound]\label{assump:tail}
For a score function $s : \Omega_X \times \Omega_Y \times \{0,1\}^n \to [r_0, \infty)$ with finite output set $\{0,1\}^n$ and a protocol with deterministic decoder $b(j,y,r)$ given the public string $r \in \Omega_R$, suppose that for each fixed $j \in \{1,\dots,2^m\}$, the map $((x,r),y) \mapsto s(x,y,b(j,y,r))$ is jointly measurable and $y \mapsto s(x,y,b(j,y,r))$ is $\mu_Y$-integrable for every $(x,r)$, and that $a(x,r)$ is measurable. Furthermore, there exists a measurable, nonnegative function $p_{\mathrm{tail}} : [r_0, \infty) \to [0, \infty)$ satisfying $\int_{r_0}^{\infty} p_{\mathrm{tail}}(u)\,\mathrm{d}u < \infty$ such that for all $j \in \{1,\dots,2^m\}$, all $r \in \Omega_R$, and all $u \ge r_0$,
\begin{equation}\label{eq:tailbound}
  \Pr_x\bigl[X_{j,r}(x) \ge u\bigr] \;\le\; p_{\mathrm{tail}}(u).
\end{equation}
\end{assumption}

The union bound over the messages of a protocol~\cite[Lemma~2 and Eq.~(S3)]{kretschmer2025demonstrating} motivates the union-bound envelope. We define it for every real argument $K \ge 1$ as follows:
\begin{equation}\label{eq:phi}
  \Phi(K) := \inf_{t \ge r_0}\biggl[t + K \int_t^{\infty} p_{\mathrm{tail}}(u)\,\mathrm{d}u\biggr].
\end{equation}
We formally define an event-ready~\cite[pp.~4287--4288]{zukowski1993event} heralded classical competitor, whose abort decision must be final before Bob's query $y$ is revealed.

\begin{definition}[Event-ready heralded protocol]\label{def:herald}
An \emph{event-ready heralded classical protocol} with $m$-bit messages consists of a measurable message map $a : \Omega_X \times \Omega_R \to \{1,\dots,2^m\}$, a measurable decoding map $b : \{1,\dots,2^m\} \times \Omega_Y \times \Omega_R \times \Omega_{R_B} \to \{0,1\}^n$ (using Bob's independent private string $r_B \in \Omega_{R_B}$ drawn from $\mu_{R_B}$), and a measurable \emph{herald bit} $h : \Omega_X \times \Omega_R \to \{0,1\}$ that does \emph{not} depend on $y$ or $r_B$. A trial is accepted if and only if $h(x,r) = 1$. Its \emph{acceptance probability} is
\begin{equation}\label{eq:acceptprob}
  \alpha := \Pr_{x,r}\bigl[h(x,r) = 1\bigr] > 0,
\end{equation}
and its \emph{heralded expected score} is
\begin{align}
  F_h &:= \E_{x,y,r,r_B}\bigl[s(x, y, b(a(x,r), y, r, r_B)) \notag \\
      &\qquad\qquad \mid h(x,r) = 1\bigr] \label{eq:heraldedscore} \\
      &= \frac{1}{\alpha}\,\E_{x,y,r,r_B}\bigl[s(x, y, b(a(x,r), y, r, r_B)) \notag \\
      &\qquad\qquad {}\times \ind{h(x,r) = 1}\bigr]. \label{eq:heraldedscore_weighted}
\end{align}
Here $\ind{\cdot}$ is $1$ if its condition holds and $0$ otherwise. Absorbing Bob's private string into the public string $r' := (r, r_B) \in \Omega_{R'} = \Omega_R \times \Omega_{R_B}$ (measure $\mu_{R'} = \mu_R \otimes \mu_{R_B}$) leaves $h'(x,r') := h(x,r)$ independent of $y$, leaves $\alpha$ and $F_h$ unchanged, and renders Bob's decoder $b'(j,y,r') := b(j,y,r,r_B)$ deterministic given $r'$.
\end{definition}

\looseness=-1 The next theorem shows that permitting an event-ready abort with acceptance probability $\alpha > 0$ increases the effective message count inside the union-bound envelope~\eqref{eq:phi} by at most a factor $1/\alpha$. This increase is at most $\log_2(1/\alpha)$ classical bits.

\begin{theorem}[Event-ready heralding theorem\leanmark]\label{thm:herald}
Fix the tail function $p_{\mathrm{tail}}$ and its envelope $\Phi$ of~\eqref{eq:phi}. Consider the event-ready heralded classical protocols (Definition~\ref{def:herald}) with $m$-bit messages and acceptance probability $\alpha > 0$ for which Assumption~\ref{assump:tail} holds with this $p_{\mathrm{tail}}$. Bob's private string is absorbed there into the public random string, $r' := (r, r_B)$ (this only enlarges the class of allowed classical protocols). Every such protocol satisfies
\begin{equation}\label{eq:thm_herald_1}
  F_h \;\le\; \Phi\bigl(2^m/\alpha\bigr).
\end{equation}
Moreover, for every real-parameter upper bound $B : [0,\infty) \to \mathbb{R}$ satisfying $\Phi(2^\xi) \le B(\xi)$ for all real $\xi \ge 0$ (in particular, the bracket of~\eqref{eq:phi} at $K = 2^\xi$ for any threshold $t \ge r_0$ and any integrable tail function above $p_{\mathrm{tail}}$, and every infimum of such brackets), every such protocol satisfies
\begin{equation}\label{eq:thm_herald_2}
  F_h \;\le\; B\bigl(m + \log_2(1/\alpha)\bigr).
\end{equation}
\end{theorem}
\begin{proof}
\looseness=-1 The proof absorbs Bob's private string into the public string $r'$ and fixes this string. We write $M_{r'}(x) := \max_j X_{j,r'}(x)$ for the mean score of the best message and $s$ for the score of the protocol's answer. Every threshold $t \ge r_0$ gives
\begin{align}
  &\E_{x,y}\bigl[s\,\ind{h(x,r)=1}\bigr] = \E_x\bigl[X_{a(x,r),r'}(x)\,\ind{h(x,r)=1}\bigr] \label{eq:thm_herald_a}\\
  &\quad\le \E_x\bigl[M_{r'}(x)\,\ind{h=1}\bigr] \label{eq:thm_herald_b}\\
  &\quad\le t\,\Pr_x[h=1] + \E_x\bigl[\max(M_{r'}(x)-t,0)\bigr] \label{eq:thm_herald_c}\\
  &\quad= t\,\Pr_x[h=1] + \int_t^{\infty}\Pr_x\bigl[M_{r'}(x)\ge u\bigr]\,\mathrm{d}u \label{eq:thm_herald_d}\\
  &\quad\le t\,\Pr_x[h=1] + 2^m\!\int_t^{\infty}p_{\mathrm{tail}}(u)\,\mathrm{d}u . \label{eq:thm_herald_chain}
\end{align}
\eqref{eq:thm_herald_a} averages over the queries first by~\eqref{eq:xjr}, as allowed for the nonnegative $s - r_0$; the herald, independent of $y$, factors out of the inner mean. \eqref{eq:thm_herald_b} replaces the sent message by the best one. \eqref{eq:thm_herald_c} averages a bound that holds on every trial, accepted or not. \eqref{eq:thm_herald_d} is the integral identity for the mean of a nonnegative variable. \eqref{eq:thm_herald_chain} is the union bound over the $2^m$ messages with~\eqref{eq:tailbound}, as in~\eqref{eq:bg_union}. The mean over $r'$ of the left side of~\eqref{eq:thm_herald_a} is $\alpha F_h$ by~\eqref{eq:heraldedscore_weighted}, and that of $\Pr_x[h=1]$, the acceptance probability at a fixed $r'$, is $\alpha$. Division by $\alpha > 0$ gives~\eqref{eq:bg_herald} for every $t \ge r_0$, and the infimum of its right side over $t$ is $\Phi(2^m/\alpha)$, which proves~\eqref{eq:thm_herald_1}. The hypothesis $\Phi(2^{\xi})\le B(\xi)$ at $\xi=m+\log_2(1/\alpha)$ then gives~\eqref{eq:thm_herald_2}~\capsulesec{Sec.~\textcolor{blue}{P3.1}}.
\end{proof}

\subsection{Certified memory for Haar-random inputs}
\looseness=-1 The bound on the DXHOG score for unnormalized complex Gaussian vectors carries over to Haar-random states for protocols without aborts~\cite[Proposition~1]{kretschmer2025demonstrating}. The next corollary combines the radial lift in \capsulesec{Sec.~\textcolor{blue}{P2.1}} with Theorem~\ref{thm:herald}. The Gaussian-tail bounds that it transfers include the exact finite-$n$ bound $B(\xi)$ built on~\cite[Eqs.~(S8) and~(S10), Lemmas~9 and~11]{kretschmer2025demonstrating}.

\begin{corollary}[Haar inputs with a Gaussian tail bound\leanmark]\label{cor:haar_herald}
Let $|\psi_x\rangle$ be Haar-random on $(\mathbb{C}^2)^{\otimes n}$ ($D = 2^n$), let $R_{\mathrm{rad}} \ge 0$ be a real-valued random variable independent of $(|\psi_x\rangle, y, r, r_B)$ with $\E_{R_{\mathrm{rad}}}[R_{\mathrm{rad}}^2] = 1$ and $R_{\mathrm{rad}} > 0$ with probability one (write $|g\rangle := R_{\mathrm{rad}}|\psi_x\rangle$; the circularly symmetric complex Gaussian vector $|g\rangle \sim \mathcal{CN}(0, D^{-1} I_D)$ is the case $2 D R_{\mathrm{rad}}^2 \sim \chi^2_{2D}$), and let $s_G(|g\rangle, y, z) = 2^n|\langle z|U_y|g\rangle|^2 - 1 \ge -1$ be the radially scaled score of \capsulesec{Eq.~\textup{\hbox{\normalfont(\textcolor{blue}{P6}\/)}}}. Consider an event-ready heralded classical protocol $(a, b, h)$ on Haar-random inputs (Definition~\ref{def:herald}) whose message $a(x,r)$ and herald $h(x,r)$ depend on $x$ only through $|\psi_x\rangle$ (\capsulesec{Sec.~\textcolor{blue}{P2.1}}), with $m$-bit messages and acceptance probability $\alpha > 0$, with Bob's private string absorbed into $r' := (r, r_B)$ as in Definition~\ref{def:herald}. Suppose Assumption~\ref{assump:tail} holds for the induced protocol on $|g\rangle$ with score $s_G$ (lower bound $r_0 = -1$) and tail bound $p_{\mathrm{tail}}$ (yielding union-bound envelope $\Phi$ in~\eqref{eq:phi}). Then the protocol's heralded expected Haar score satisfies
\begin{equation}\label{eq:cor_haar_1}
  F_h \;\le\; \Phi\bigl(2^m/\alpha\bigr),
\end{equation}
and for every real-parameter upper bound $B : [0,\infty) \to \mathbb{R}$ satisfying $\Phi(2^\xi) \le B(\xi)$ for all real $\xi \ge 0$,
\begin{equation}\label{eq:cor_haar_2}
  F_h \;\le\; B\bigl(m + \log_2(1/\alpha)\bigr).
\end{equation}
\end{corollary}
\begin{proof}
\looseness=-1 The induced protocol applies the message map and the herald of the protocol to the direction $|g\rangle/\|g\|$ of its input, with the same messages and accepted trials. Its score obeys $s_G+1=R_{\mathrm{rad}}^2(s+1)$, with a radius that is independent of the pair $(s,h)$ and has $\E_{R_{\mathrm{rad}}}[R_{\mathrm{rad}}^2]=1$. The heralded score of the induced protocol is therefore
\begin{align}
  &\E_{g,y,r,r_B}[s_G\mid h=1] \notag\\
  &\quad= \E_{g,y,r,r_B}\bigl[R_{\mathrm{rad}}^2(s+1)\mid h=1\bigr]-1 \label{eq:cor_haar_means_a}\\
  &\quad= \E_{R_{\mathrm{rad}}}[R_{\mathrm{rad}}^2]\,\E_{x,y,r,r_B}[s+1\mid h=1]-1 = F_h, \label{eq:cor_haar_means}
\end{align}
as in~\cite[Proposition~1]{kretschmer2025demonstrating} (without aborts). Theorem~\ref{thm:herald} at acceptance $\alpha$ gives~\eqref{eq:cor_haar_1} and~\eqref{eq:cor_haar_2}~\capsulesec{Sec.~\textcolor{blue}{P3.4.3}}.
\end{proof}

\looseness=-1 Inverting $B(\xi)$ under either Theorem~\ref{thm:herald} or Corollary~\ref{cor:haar_herald} yields an explicit deterministic lower bound on the classical message length $m$, formalized in the following corollary. The infimum in its Eq.~\eqref{eq:continv} is read as zero when no $\xi \ge 0$ satisfies $B(\xi) \ge \varepsilon$.

\begin{corollary}[Certified bits with event-ready heralding\leanmark]\label{cor:bits}
Under the hypotheses of Theorem~\ref{thm:herald} or of Corollary~\ref{cor:haar_herald}, let $B : [0,\infty) \to \mathbb{R}$ satisfy $\Phi(2^\xi) \le B(\xi)$ for all real $\xi \ge 0$, and define its continuous generalized inverse as follows:
\begin{equation}\label{eq:continv}
  m_{\mathrm{LB}}^{\mathrm{c}}(\varepsilon) := \inf\bigl\{\xi \ge 0 : B(\xi) \ge \varepsilon\bigr\}.
\end{equation}
Let $\varepsilon \in \mathbb{R}$ and $\alpha \in (0,1]$. Then every event-ready heralded classical protocol with $m$-bit messages ($m \in \mathbb{N}$), acceptance probability $\alpha' := \Pr_{x,r}[h=1] \ge \alpha$, and heralded score $F_h \ge \varepsilon$ satisfies
\begin{equation}\label{eq:mcert}
  m \;\ge\; m_{\mathrm{cert}} \;:=\; \bigl\lceil m_{\mathrm{LB}}^{\mathrm{c}}(\varepsilon) - \log_2(1/\alpha) \bigr\rceil.
\end{equation}
\end{corollary}
\begin{proof}
\looseness=-1 The protocol's own acceptance probability obeys $\alpha \le \alpha' \le 1$, so the length $\xi' := m + \log_2(1/\alpha')$ is not negative. The bound~\eqref{eq:thm_herald_2}, or~\eqref{eq:cor_haar_2}, at the acceptance $\alpha'$ and the score $F_h \ge \varepsilon$ give the first of the lines as follows:
\begin{gather}
  \varepsilon \le F_h \le B(\xi'), \label{eq:cor_bits_score}\\
  m_{\mathrm{LB}}^{\mathrm{c}}(\varepsilon) \le \xi' \le m + \log_2(1/\alpha). \label{eq:cor_bits_inf}
\end{gather}
\eqref{eq:cor_bits_score} places $\xi'$ in the set of~\eqref{eq:continv}, which gives the first inequality of~\eqref{eq:cor_bits_inf}, and $\alpha' \ge \alpha$ gives the second. The integer $m$ thus satisfies~\eqref{eq:mcert}~\capsulesec{Sec.~\textcolor{blue}{P3.2}}.
\end{proof}

\subsection{Herald timing and finite-sample interpretation}
\looseness=-1 A remark and a statistical rule connect Theorem~\ref{thm:herald} and Corollaries~\ref{cor:haar_herald}--\ref{cor:bits} to the experiments in Sec.~\ref{sec:results} and the hardware procedures in \capsulesec{Secs.~\textcolor{blue}{P5} and~\textcolor{blue}{R9}--\textcolor{blue}{R11}}.

\begin{remark}[Query-independent herald and trusted isolation]\label{rem:strict}
\looseness=-1 If the abort bit $h$ were permitted to depend on Bob's query $y$, a classical zero-bit competitor could trivially post-select on easy queries. This selection mirrors the detection loophole of Bell tests~\cite[p.~682]{hensen2015loophole}. Theorem~\ref{thm:herald} therefore strictly requires $h = h(x,r)$. The runs of this article compile the query into the circuit itself, a stronger assumption than the preloading of~\cite[p.~4]{kretschmer2025demonstrating} (note of Table~\ref{tab:compare}). Theorem~\ref{thm:herald} then applies only under an explicit trusted-isolation assumption that no operation before the time cut or before the readout of the herald has access to $y$ \capsulesec{Sec.~\textcolor{blue}{R6.2}}. A \emph{preloaded} run, in which Bob's query exists before Alice's state is prepared, does not close the setting-independence loophole~\cite[p.~5]{kretschmer2025demonstrating}. A statistical check of marginal independence between $h$ and $y$ serves as a sanity check rather than a proof of $h = h(x,r)$. A message of one classical bit that depends on~$y$ reaches the expected score~$1/2$. This score lies above every run mean (at most~$\certMean$) and above the mean~$\kgdXEB$ of the reference experiment~\cite[p.~4]{kretschmer2025demonstrating}. The bit names the more likely of two fixed outcomes $z \neq z'$, and Bob outputs that outcome \capsulesec{Sec.~\textcolor{blue}{P3.3}}.
\end{remark}

\looseness=-1 An experimental certificate applies Corollary~\ref{cor:bits} to \emph{joint} one-sided lower confidence bounds $(\varepsilon_{\mathrm{LCB}}, \alpha_{\mathrm{LCB}})$, computed on the raw mean score $\bar{s}$ and the acceptance fraction of fresh one-shot trials under a statistical protocol fixed before the data \capsulesec{Secs.~\textcolor{blue}{R10} and~\textcolor{blue}{R11}}. Section~\ref{sec:meth_bob} treats Bob's measurement on a qubit line and the graph-frequency reading of the score that Theorem~\ref{thm:herald} bounds.

\section{Line circuits and graph-frequency scoring}\label{sec:meth_bob}
The query graph gives the basis for reading the score and a lower bound on the two-qubit gate count of Bob's measurement. Equation~\eqref{eq:graphform} writes Bob's basis as a graph-state basis up to one-qubit gates. Proposition~\ref{prop:gfscore} relates the score to the records' energy share at one graph frequency. Section~\ref{sec:linecost} bounds the gate count of a query on a line of qubits.

\subsection{Graph form of the query and its score}
\looseness=-1 Bob's stabilizer basis $\{U_y^\dagger|z\rangle : z \in \{0,1\}^n\}$ is a graph-state basis on the $n$ qubits, up to one-qubit Clifford gates and a relabeling of the outcomes (Sec.~\ref{sec:bg_graph}). Every Clifford unitary $C \in \mathcal{C}_n$ has a simple graph $\mathsf{G}$ on the qubits $\{0,\dots,n-1\}$, a product $C_{\mathrm{loc}}$ of one-qubit Clifford gates, and an \emph{affine $\Ftwo$-bijection} $z \mapsto \tilde{z}$ of $\{0,1\}^n$ such that, up to a phase that may depend on $z$,
\begin{equation}\label{eq:graphform}
  C|z\rangle = C_{\mathrm{loc}} Z^{\tilde{z}} |\mathsf{G}\rangle \quad \text{for every } z \in \{0,1\}^n .
\end{equation}
The bijection is $\tilde{z} = z'_0 + \mathbf{A}z$, with an invertible binary matrix $\mathbf{A}$, a fixed string $z'_0$ and sums modulo~$2$, and $Z^{\tilde{z}}$ is the product of the $Z_q$ with $\tilde{z}_q = 1$. A query graph of a query $y$ is a graph $\mathsf{G}$ for $C = U_y^{\dagger}$. The graph form~\eqref{eq:graphform} follows from~\cite[Theorem~1,~p.~3]{vandennest2004graphical} and~\cite[Proposition~3, p.~16]{hein2006entanglement}, and the proofs document gives its formal statement, its proof, and its Lean verification \capsulesec{Sec.~\textcolor{blue}{P6.1}}. The reference experiment already measured in a circuit of this form~\cite[App.~H.3]{kretschmer2025demonstrating}.

The next proposition states the graph-frequency reading of the score for one query, in the notation of~\eqref{eq:graphform} with $C = U_y^{\dagger}$.
\begin{proposition}[Graph-frequency reading of the score\leanmark]\label{prop:gfscore}
Let the basis of a query $y$ have the graph form~\eqref{eq:graphform} for $C = U_y^{\dagger}$, with graph $\mathsf{G}$, gates $C_{\mathrm{loc}}$ and labels $z \mapsto \tilde{z}$. For each qubit $q \in \{0,\dots,n-1\}$, let $N_{\mathsf{G}}(q) \in \{0,1\}^n$ be the indicator vector of the neighbors of $q$ in $\mathsf{G}$, let
\begin{equation}\label{eq:gfscore_gen}
  g_q := C_{\mathrm{loc}} X_q Z^{N_{\mathsf{G}}(q)} C_{\mathrm{loc}}^{\dagger},
\end{equation}
where $Z^{N_{\mathsf{G}}(q)}$ applies $Z$ to every neighbor of $q$, and let
\begin{equation}\label{eq:gfscore_lap}
  \mathcal{L}_y := \sum_{q=0}^{n-1} 2^{q} (I - g_q).
\end{equation}
The operator $\mathcal{L}_y$ is Hermitian and positive semidefinite. It acts on the $D$ record indices as a weighted graph Laplacian with unit-modulus edge phases, plus a nonnegative diagonal potential. Its eigenvectors are the states $C_{\mathrm{loc}} Z^{\tilde{z}} |\mathsf{G}\rangle$, with the $D$ distinct eigenvalues
\begin{equation}\label{eq:gfscore_freq}
  2\sum_{q=0}^{n-1} 2^{q} \tilde{z}_q,
\end{equation}
the graph frequencies of the query in its chosen graph form. The score of a trial with records $x$ and reported outcome $z$ is
\begin{equation}\label{eq:gfscore}
  s(x,y,z) = D\,\bigl|\langle \mathsf{G}|\, Z^{\tilde{z}} C_{\mathrm{loc}}^{\dagger} |\psi_x\rangle\bigr|^2 - 1,
\end{equation}
that is, $D$ times the share of the energy of the records at the graph frequency of $\tilde{z}$, minus one.
\end{proposition}
\begin{proof}
\looseness=-1 The Hermitian stabilizer $g_q$ has eigenvalue $(-1)^{\tilde z_q}$ on $C_{\mathrm{loc}} Z^{\tilde z}|\mathsf{G}\rangle$~\cite[Eq.~(29)]{hein2006entanglement}, so $2^q(I-g_q)$ contributes zero or $2^{q+1}$. The stated eigenvalues follow, nonnegative and distinct for distinct labels. The Pauli $g_q$ swaps pairs of record indices with conjugate unit-modulus phases or acts diagonally by signs. Each term $I-g_q$ is a graph Laplacian on disjoint edges with these edge phases or a nonnegative diagonal potential. Their weighted sum has the stated form. A graph Laplacian is a degree matrix minus a weight matrix~\cite[Sec.~II-B]{shuman2013emerging}. The graph form~\eqref{eq:graphform} turns the squared overlap in~\eqref{eq:score} into the energy fraction at that frequency~\capsulesec{Sec.~\textcolor{blue}{P6.3}}.
\end{proof}

\subsection{Circuit cost of a query on a qubit line}\label{sec:linecost}
\looseness=-1 This subsection bounds the gate complexity of a query, the number of two-qubit gates with which the quantum receiver answers it. Every CZ gate adds noise, so this count limits the score. The bound rests on the entanglement that the basis of the query carries across each cut of the line, the cut entanglement entropy $E_k$ of Sec.~\ref{sec:bg_stab}. It equals the $\Ftwo$-rank of the block of the adjacency matrix $\mathsf{A}$ of the query graph, Eq.~\eqref{eq:graphform}, that joins the qubits $0,\dots,k$ to the others \capsulesec{Sec.~\textcolor{blue}{P6.2}}. Every circuit $M_{\mathrm{B}}$ of one-qubit gates and CZ gates between neighbors that measures in the query basis, without extra qubits or earlier readouts (Sec.~\ref{sec:bg_gates}), obeys
\begin{equation}\label{eq:linecost_total}
  \#\mathrm{CZ}(M_{\mathrm{B}}) \;\ge\; \sum_{k=0}^{n-2} E_k
\end{equation} \capsulesec{Sec.~\textcolor{blue}{P4.2}}. Its largest value over all queries is
\begin{equation}\label{eq:linecost_max}
  \max_{y} \sum_{k=0}^{n-2} E_k \;=\; \left\lfloor \frac{n^2}{4} \right\rfloor
\end{equation} \capsulesec{Sec.~\textcolor{blue}{P4.3}}. One fixed sequence of $2\lfloor n^2/4 \rfloor$ CZ gates, with one-qubit Clifford gates that depend on the query, measures in every stabilizer basis up to a relabeling of the outcomes \capsulesec{Sec.~\textcolor{blue}{P4.4}}. The worst query thus costs between $\lfloor n^2/4 \rfloor$ and $2\lfloor n^2/4 \rfloor$ CZ gates on a line. These results belong to the circuit design of the experiment and not to the classical bound. Their statements, their proofs, and their Lean verification, with its coverage, are in \capsulesec{Secs.~\textcolor{blue}{P1} and~\textcolor{blue}{P4}}. Section~\ref{sec:limits} sets this cost beside those of loading and of classical receivers.

\subsection{Implementation}\label{sec:meth_impl}
\looseness=-1 Alice's Haar-random target is compiled anew for each trial into a one-dimensional template of $L = \storLayers$ layers of fixed native CZ gates, on a chain chosen from live calibration data \capsulesec{Sec.~\textcolor{blue}{R9}}. The graph and the one-qubit gates of the graph forms of all \qgQueries\ queries with outcomes pass an exact check, and the labels of the outcomes a numerical check \capsulesec{Secs.~\textcolor{blue}{R7} and~\textcolor{blue}{R7.1}}. Their summed cut ranks average \qgCutSumMean, and the largest is \qgCutSumMax. Bob's circuits in the runs come from a beam-search synthesis and not from the fixed layout of Sec.~\ref{sec:linecost} \capsulesec{Sec.~\textcolor{blue}{R9.4}}. They hold $\storCZBob$ CZ gates on average in every run, close to the average of the lower bounds.

\renewcommand{\dbltopfraction}{0.84}
\section{Experimental results}\label{sec:results}
\looseness=-1 Table~\ref{tab:compare} summarizes the experimental parameters of the four runs, with the detailed settings in \capsulesec{Secs.~\textcolor{blue}{R9}--\textcolor{blue}{R11}}. Runs~1 and~2 measure a register of $n = \certQubits$ qubits without storage. Runs~3 and~4 store it for $T = \storTimeUs$ and $\storIITimeUs\,\mu\mathrm{s}$, each in a bare arm of $n$ and a heralded arm of $n + 2$ qubits. The certificates use fresh one-shot trials and raw outcomes, without error mitigation or post hoc selection.
Table~\ref{tab:compare} also gives, for each run or arm, the number of trials with outcomes (accepted trials in a heralded arm) and their mean score ($\pm 1$~SE). The lowered score $\varepsilon$ of a run is its mean score less $\certZ$ SEs in Runs~1 and~2 and in the bare arms of Runs~3 and~4, and less $\storZj$ SEs for the accepted heralded trials in Runs~3 and~4 (see the Appendix).

Fig.~\ref{fig:graphfreq} compares the scores of the runs with classical memories of $m$ bits and with classical receivers over their memory grids. Run~2 holds $\certIILowBatchJobs$ consecutive low-scoring jobs, all retained, and the job means and acceptances of Runs~3 and~4 vary more than sampling predicts \capsulesec{Secs.~\textcolor{blue}{R10} and~\textcolor{blue}{R3}}.

\begin{figure*}[!t]
  \centering
  \makebox[\linewidth][c]{\includegraphics{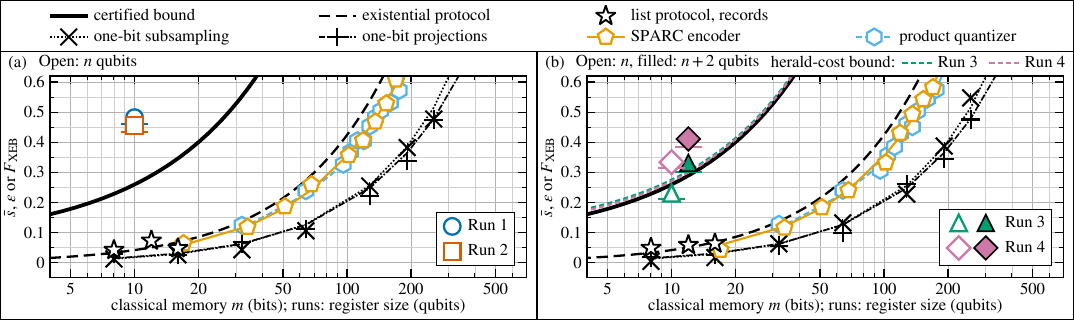}}
  \caption{Mean score against the classical memory $m$ for (a)~Runs~1 and~2 and (b)~Runs~3 and~4. Each run marker sits at its register size, with a bar from its mean to its lowered score. Each classical receiver (two one-bit sketches and two vector quantizers, Sec.~\ref{sec:res_classical}) is evaluated in both parts, on the records and queries of the runs of that part: its symbols show means over \gfEvalTrials\ trials per run, pooled within the part ($\pm 1$~SE), and its line the scores predicted from the mean fidelities. Stars show the list protocol on the records.}
  \label{fig:graphfreq}
\end{figure*}

\subsection{Certificate runs without storage}\label{sec:res_t0}
\looseness=-1 \emph{Result.} Run~1 gives $\bar{s} = \certMean \pm \certSE$ and $\varepsilon = \certEps$ (Fig.~\ref{fig:graphfreq}(a)), and the exact finite-$n$ bound gives $\certBits$ classical bits against $n = \certQubits$ qubits. Run~2 gives $\certIIBits$ bits ($\varepsilon = \certIIEps$). A classical one-way protocol that reaches the score $\varepsilon$ of a run needs at least $\certBitsCeil$ (Run~1) or $\certIIBitsCeil$ (Run~2) bits, more than $n$.

\looseness=-1 \emph{Loopholes.} The statement that a run supports $m > n$ rests on assumption~(a) and leaves the loopholes (b) to~(e) open. The reference experiment, with true random inputs and a later query (Table~\ref{tab:compare}), names two loopholes of its own~\cite[pp.~4 and~5]{kretschmer2025demonstrating}. Items~(a) to~(e) are written here for Runs~1 and~2 and given in full in \capsulesec{Sec.~\textcolor{blue}{R10}}. (a)~The classical competitor is a one-way protocol under the tail bound of Assumption~\ref{assump:tail} and the exact bound of~\cite[App.~G]{kretschmer2025demonstrating}. (b)~Bob's bases were compiled into the circuits before execution, so each run relies on the trusted isolation of Remark~\ref{rem:strict} and leaves the setting-independence loophole open. (c)~Only the $\certQubits$ qubits are assumed to carry information about $x$ across the time cut. The control system keeps the compiled circuit and, for every qubit, a frame phase of the virtual $Z$ rotations that depends on $x$; these are assumed to act only as those rotations; counted as message, they would exceed every certificate \capsulesec{Sec.~\textcolor{blue}{R6.2}}. Every transmon is assumed to stay in its two computational levels (leakage was not measured). (d)~The inputs of every trial are fresh, the loss of a job is assumed to depend on neither its inputs nor its outcomes, and $\varepsilon$ is read in the normal approximation as a lower bound on the mean of the expected scores over the run as it happened. (e)~The inputs of Run~1 are pseudo-random, which does not suffice for a provable advantage by~\cite[p.~4]{kretschmer2025demonstrating} (a competitor that has the generator and the seed needs no message), and those of Run~2 come from an uncertified hardware source assumed uniform and unknown to the device.

\subsection{Heralded storage runs}\label{sec:res_storage}
\looseness=-1 The two storage runs were made on \storDevice. Each trial stores the register for a time $T$ in a heralded arm (iceberg code~\cite{self2024protecting}) and in a bare arm. Run~3 ($T = \storTimeUs\,\mu\mathrm{s}$) tests whether the herald certifies more than $n$ bits and more than bare storage. Run~4 ($T = \storIITimeUs\,\mu\mathrm{s}$) was defined after the reading of Run~3. It tests the same against the $n + 2 = \storRegisterQubits$ qubits of the stored register.
A day check admitted Run~3 at its second attempt, and Run~4 ran only in stretches opened by $\gatePasses$ of $\gateMade$ device checks (in order: pass, fail, pass, fail, fail, pass, pass), each requiring $\gateCheckP$ projected heralded bits and a lead of $\gateCheckLead$ bit \capsulesec{Sec.~\textcolor{blue}{R11}}.

\looseness=-1 \emph{Results.} The heralded arm accepts $\storHerAlpha$ of the trials in Run~3 and certifies $\storHerBits$ bits, more than $n = \storQubits$ but not $n + 2$. Bare storage of the same trials certifies $\storBareBits$ bits, fewer than $n$. The heralded arm accepts $\storIIHerAlpha$ in Run~4 and certifies $\storIIHerBits$ bits, more than both $n + 2$ and the $\storIIBareBits$ bits of bare storage. That bare arm exceeds $n$ without a code, but not the $\levelsQutritN$ qubit equivalents of its $n$ transmons with the second excited level. The heralded bits are $\storAzumaHerBits$ and $\storIIAzumaHerBits$ under an acceptance bound that needs no independent trials \capsulesec{Sec.~\textcolor{blue}{R11}}. The finite-sample test \capsulesec{Sec.~\textcolor{blue}{R12}} does not reject $n$-bit classical protocols for the heralded arm of Run~3 when its lost trials take the floor score $r_0 = -1$ of~\eqref{eq:score}. It rejects them when the lost trials are ignored.
Runs~3 and~4 began after a pilot at $n = \gOneAQubits$, with the herald behind bare storage, had closed the storage experiment under the earlier rules. The new rules and the jobs that returned no outcomes are specified in~\capsulesec{Sec.~\textcolor{blue}{R11}}.

\looseness=-1 \emph{Loopholes.} Items (a) to~(e) apply as for Run~2. Both arms use the same pairs of a target and a basis in neighboring circuits, on a chain and window chosen for the heralded arm, and item~(d) then assumes that nothing passes between the two circuits of a pair. The heralded certificates are statements about nodes that may abort before the query and accept at least as often as the run's acceptance bound (Corollary~\ref{cor:bits}): scored over all trials, with an aborted trial counted as a random answer of mean score zero, the heralded arms lie below the bare arms. The time cut lies, against $n$, after the herald is read, so Run~3 certifies a longer, post-selected preparation rather than the register in storage. The cut lies, against $n + 2$, inside the storage window \capsulesec{Sec.~\textcolor{blue}{R8}}. The $\storRegisterQubits$ transmons span, with the second excited level, $\levelsQutritNPlusTwo$ qubit equivalents, which neither heralded certificate exceeds, and leakage was not measured.

\subsection{Store-and-query performance of classical receivers}\label{sec:res_classical}
\looseness=-1 Table~\ref{tab:compare} reports two metrics for each run. The certified bits in group~(a) give, up to the loopholes of Secs.~\ref{sec:res_t0} and~\ref{sec:res_storage}, a lower bound on the memory any classical node needs to reach the lowered score. The list bits in that group give the least whole-bit cost for the existential list protocol in~\cite{kretschmer2025demonstrating} to reach that score. The classical memory needed for a lowered score thus lies between the certified bits and the bits of the list protocol, and this gap remains open. Metric~(b) is the memory with which implementable classical receivers reach the same lowered scores on the records and queries of the runs. Four receivers were implemented. Each keeps $m$ bits of the records, rebuilds a vector from these bits and shared randomness, and answers a query with the most probable outcome of that vector. The two one-bit sketches keep signs: of the real and imaginary parts of the records at shared random positions (one-bit subsampling), or of shared random projections of the records (one-bit projections). The two vector quantizers are a SPARC encoder~\cite{venkataramanan2014lossy} and a product quantizer~\cite{jegou2011product}. Table~\ref{tab:compare} lists the cheaper vector quantizer for each arm. The list bits and receiver bits of a heralded arm are those of protocols that abort before the query with the acceptance of the run; the receivers set their threshold on the evaluated sample \capsulesec{Sec.~\textcolor{blue}{R7.2}}. Figs.~\ref{fig:graphfreq}(a) and~(b) place every arm at its register size far to the left of the memories at which the list protocol and the receivers reach its score. The mean score is the only statistic of the reported graph frequencies for which we prove a classical bound.

\looseness=-1 Fig.~\ref{fig:graphfreq}(b) marks each bare arm at $n$ qubits and each heralded arm at $n + 2$ qubits. Its two colored bound curves include the cost of the corresponding herald (Corollary~\ref{cor:bits}). The list and receiver symbols use protocols that always return an outcome, so they leave out what an abort saves in a heralded arm. At the lowered scores of Runs~1 and~2, the SPARC encoder needs $\gfSparcBitsI$ and $\gfSparcBitsII$ bits, the product quantizer $\gfProductBitsI$ and $\gfProductBitsII$ bits, and the one-bit sketches $\gfSketchBitsMinA$ to $\gfSketchBitsMaxA$ bits, against $\certBits$ and $\certIIBits$ certified bits and a register of $\certQubits$ qubits. Over the four arms of Runs~3 and~4, the SPARC encoder needs $\gfSparcBitsMinB$ to $\gfSparcBitsMaxB$ bits, the product quantizer $\gfProductBitsMinB$ to $\gfProductBitsMaxB$ bits, and the one-bit sketches $\gfSketchBitsMinB$ to $\gfSketchBitsMaxB$ bits, against $\storBareBits$ to $\storIIHerBits$ certified bits and registers of $\storQubits$ or $\storRegisterQubits$ qubits. These bits are interpolated between the tested memory sizes of each receiver, and their bootstrap SEs of $\gfReceiverSEMin$ to $\gfReceiverSEMax$ bits cover the sampling of the trials only. In every arm the one-bit sketches need $\gfSketchOverBestMin$ to $\gfSketchOverBestMax$ times the bits of the cheaper vector quantizer, which needs $\gfBestOverCertMin$ to $\gfBestOverCertMax$ times the certified bits and no fewer bits than the list protocol. All of these are costs of known receivers, not lower bounds, and a better receiver may need fewer. The lowered scores of Runs~1 and~2 and of both Run~4 arms exceed the applicable bound at their register sizes. The lowered scores of both Run~3 arms fall below it.

\section{Simulations}\label{sec:sim}
\looseness=-1 This section sets simulations beside the measurements of Sec.~\ref{sec:results}: a noise-free reference, a device noise model built from the calibration stored with each job, and registers of larger size. All simulations were made after the readings of the runs, and none enters a certificate. Table~\ref{tab:noise_model} lists the simulations beside the measured values, with the columns of Table~\ref{tab:compare}. \nmProvisionalNote

\begin{table*}[t]
	\centering
	\caption{Simulation parameters and results.}
	\label{tab:noise_model}
	\footnotesize
	\setlength{\tabcolsep}{0.55pt}
	\newsavebox{\noisemodelbox}%
	\begin{lrbox}{\noisemodelbox}
\providecommand{\nmTableFigStorage}{\textcolor{blue}{R5}}%
\begin{tabular}{|c|l|l|c|c|c|c|c|c|c|c|c|c|c|c|c|}
\Xhline{0.8pt}
\multicolumn{5}{|c|}{Simulation} & \multicolumn{2}{c|}{\makecell{Share of\\accepted trials}} & \multicolumn{3}{c|}{Mean score} & \multicolumn{3}{c|}{Lower bound on $m$ (bits)} & \multicolumn{3}{c|}{\makecell{Classical side\\at the model score}} \\
\cline{1-5}\cline{6-7}\cline{8-10}\cline{11-13}\cline{14-16}
Fig. & \multicolumn{2}{l|}{Run} & \makecell{Storage\\$T$ ($\mu\mathrm{s}$)} & Trials & Model & Measured & No noise & Model & Measured & No noise & Model & Measured & Threshold & \makecell{List\\bits} & \makecell{Receiver\\bits} \\
\Xhline{0.8pt}
\textcolor{blue}{R6} & \multicolumn{2}{l|}{1} & -- & 100 & -- & -- & $0.8014$ & $0.4477 \pm 0.0028$ & $0.4818 \pm 0.0041$ & $51.28$ & $22.1 \pm 0.2$ & $24.69$ & $10$ & $101$ & $123$ \\
\hline
\textcolor{blue}{R6} & \multicolumn{2}{l|}{2} & -- & 100 & -- & -- & $0.8011$ & $0.4860 \pm 0.0040$ & $0.4560 \pm 0.0042$ & $51.25$ & $25.0 \pm 0.3$ & $22.68$ & $10$ & $111$ & $127$ \\
\hline
\multirow{4}{*}{\nmTableFigStorage, \textcolor{blue}{R6}} & \multirow{2}{*}{3} & bare & \multirow{2}{*}{$16.64$} & 100 & -- & -- & $0.8012$ & $0.3113 \pm 0.0019$ & $0.2305 \pm 0.0038$ & $51.24$ & $12.2 \pm 0.1$ & $6.95$ & $10$ & $69$ & $83$ \\
\cline{3-3}\cline{5-16}
 & & herald. &  & 100 & $0.5098 \pm 0.0003$ & $0.4932$ & $0.8012$ & $0.3788 \pm 0.0023$ & $0.3313 \pm 0.0057$ & $51.18$ & $15.3 \pm 0.2$ & $11.84$ & $10$; $12$ & $81$ & $90$ \\
\cline{2-16}
 & \multirow{2}{*}{4} & bare & \multirow{2}{*}{$8.32$} & 100 & -- & -- & $0.8011$ & $0.3038 \pm 0.0024$ & $0.3338 \pm 0.0039$ & $51.25$ & $11.7 \pm 0.2$ & $13.72$ & $10$ & $67$ & $83$ \\
\cline{3-3}\cline{5-16}
 & & herald. &  & 100 & $0.6838 \pm 0.0002$ & $0.6313$ & $0.8011$ & $0.3349 \pm 0.0027$ & $0.4109 \pm 0.0051$ & $51.20$ & $12.9 \pm 0.2$ & $18.16$ & $10$; $12$ & $72$ & $87$ \\
\Xhline{0.8pt}
\end{tabular}%
	\end{lrbox}%
	\parbox{\wd\noisemodelbox}{%
		\usebox{\noisemodelbox}\par\smallskip
		\raggedright Fig.: figures that draw the row, with the prefix R for a figure of~\capsulecite. Herald.: heralded arm (mean score of the accepted trials). $\pm$: one standard error (SE), for the model that of its sample. Columns: those of Table~\ref{tab:compare}. No noise: the compiled circuits of all trials of the run. Model: \nmPairs\ trials of each arm from each of \nmJobs\ jobs spread evenly over the run, each job with the calibration stored with it. Figs.~\ref{fig:sim_time}(b) and~(c): registers of $n = 10$ and $n = 20$ qubits at the assumed loading fidelities $F = 1$, $\nmFidMid$, and $\nmFidLow$, with \nmLoadingBases\ query bases and \nmLoadingTrials\ trials per arm; every qubit carries the mean noise of the chain of Run~4 (relaxation time $T_1 = \nmUniformTone\,\mu\mathrm{s}$, dephasing time $T_2 = \nmUniformTtwo\,\mu\mathrm{s}$, CZ error $\nmUniformCZ \times 10^{-3}$).%
	}%
\end{table*}

\subsection{Noise-free reference and noise model}\label{sec:sim_model}
\looseness=-1 \emph{Noise-free reference.} The stored outcome distributions of the compiled circuits give a mean score of $\nmIdealScore$ in each run, below~$1$ because the compiled state preparations reach a mean fidelity of $\nmCompileFidelity$ with their targets. A noise-free processor would certify about $\nmIdealBits$ bits with the trial counts of the runs. A register that holds the targets exactly would score $\nmTargetScore$ and certify about $\nmTargetBits$ bits.

\looseness=-1 \emph{Noise model.} The model simulates the frozen circuits of a sample of trials exactly, as density matrices. It takes every noise value from the calibration stored with the job: the gate errors, the assignment errors of the readout, the relaxation time $T_1$, and the dephasing time $T_2$ \capsulesec{Sec.~\textcolor{blue}{R14.3}}. No value is fitted to the outcomes. The model leaves out crosstalk, dephasing beyond the reported $T_2$, leakage, effects of the herald readout on the data qubits beyond their idle wait, and drift after the calibration.

\looseness=-1 \emph{Operating points.} Table~\ref{tab:noise_model} compares the model with the four runs. The bounds of the two simulations are those of a run of the measured number of trials at the simulated values. The classical side gives the threshold in qubits, the list bits, and the receiver bits of Table~\ref{tab:compare} at the lowered score of such a run at the model values. The modeled mean scores differ from the measured ones by at most $\nmScoreGapMax$, and the modeled bounds differ from the certified bits by at most $\nmBitsGapMax$ bits. The reported noise thus accounts for most of the distance between the runs and the noise-free reference. The differences exceed the SEs of Table~\ref{tab:noise_model}. The measured scores of the \nmArms\ arms deviate from the model by $\nmScoreRms\%$ in the root mean square of their logarithms. The SEs of Table~\ref{tab:noise_model} cover sampling only, and the error of the model at other storage times and register sizes is not known. The runs do not tell the omitted effects apart, so we attribute the deviations to none of them. The calibrations of the two storage days do not explain why Run~4 scored higher than Run~3.

\emph{Scan.} A scan that multiplies one group of the reported noise values by a factor finds no single factor that gives the three measured values of a storage run \capsulesec{Fig.~\textcolor{blue}{R6} and Sec.~\textcolor{blue}{R14.7}}. The scan fits nothing: Table~\ref{tab:noise_model} keeps the reported values.

\subsection{Storage time}\label{sec:sim_storage}
\begin{figure}[!t]
  \centering
  \makebox[\linewidth][c]{\includegraphics{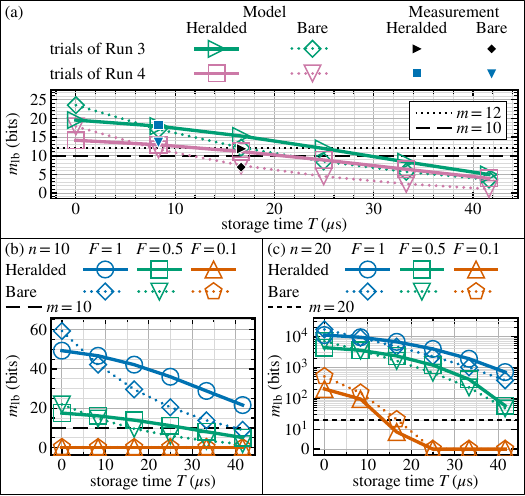}}
  \caption{\looseness=-1 Noise model against the storage time $T$: the lower bound $m_{\mathrm{lb}}$ on $m$ of Corollary~\ref{cor:bits}, before rounding up (parameters in Table~\ref{tab:noise_model}). (a)~Trial samples of Runs~3 and~4 (standard errors at most $\nmSweepBitsSEMax$ bits); filled markers: the measured arms (Table~\ref{tab:compare}). (b),~(c)~Registers of $n = 10$ and $n = 20$ qubits at an assumed loading fidelity $F$. Storage and query carry the noise; no loading circuit is simulated.}
  \label{fig:sim_time}
\end{figure}

\looseness=-1 The model repeats the sampled trials of Runs~3 and~4 with storage windows of $0$ to $5$ blocks of $\nmBlockUs\,\mu\mathrm{s}$, each block with the pulses of the runs. Run~4 used one block and Run~3 two. Fig.~\ref{fig:sim_time}(a) plots against $T$ the lower bound $m_{\mathrm{lb}}$ on $m$ of Corollary~\ref{cor:bits} for a run of the measured size. The mean score of the bare arm falls with $T$. The heralded arm loses a smaller share of its score and loses accepted trials instead. The code costs the heralded arm \storCZCode\ CZ gates and one readout time, so the bare arm certifies more bits at $T = 0$. The heralded arm leads from about $\nmLeadFromIII$ and $\nmLeadFromIV\,\mu\mathrm{s}$ on for the samples of Runs~3 and~4, and it stays ahead up to $\nmSweepMaxUs\,\mu\mathrm{s}$. The measured arms of both storage runs show the same order as the model at their storage times, with a larger lead of the herald than in the model (Table~\ref{tab:noise_model}).

\subsection{Larger registers}\label{sec:sim_larger}
\looseness=-1 A further simulation asks what storage and query alone cost at $n = 10$ and $n = 20$ qubits (note of Table~\ref{tab:noise_model}). It follows Pauli errors through the Clifford gates of an exactly loaded register and scales the score for an assumed loading fidelity $F$ \capsulesec{Sec.~\textcolor{blue}{R14.6}}. No loading circuit is simulated, so $F$ is an assumed value and not a prediction. Fig.~\ref{fig:sim_time}(c) shows that a heralded register of $n = 20$ data qubits, $22$ with its code, would certify about $\nmLoadingBitsHOneXX$, $\nmFidBitsMidHOneXX$, and $\nmFidBitsLowHOneXX$ bits after one block at $F = 1$, $\nmFidMid$, and $\nmFidLow$. Its advantage at this size needs $F$ above about $\nmFidNeedHOneXX$ after one block and above about $\nmFidNeedHLastXX$ after $\nmSweepMaxUs\,\mu\mathrm{s}$. Fig.~\ref{fig:sim_time}(b) shows the same bound for $n = 10$ qubits. These values show what storage and query cost at a given loading fidelity, not what a present processor reaches. Section~\ref{sec:limits} states the limits of the measured claims.

\section{Limitations and open issues}\label{sec:limits}

Six limits bound the claims of this article. The bound covers unstructured records only: complex Gaussian amplitudes, independent of a uniformly random query. One register answers one query with one sample, and only a referee who keeps the records can compute its score \capsulesec{Sec.~\textcolor{blue}{R6.1}}. The queries were compiled into the circuits before execution, so they are late only under the trusted isolation of loophole~(b). The certificate concerns the mean score of the graph frequencies reported for stabilizer queries on the $n$ processor qubits, and the runs compute no property of a sensor graph. The list bits and metric~(b) are costs and exclude no classical receiver with less memory. Run~2 lies at the edge of $n$ and Run~3 at it or below it, once dependence between jobs, the small number of batches, or its lost jobs are allowed for. Three issues are open: runs beyond the single size $n = \certQubits$, runs whose queries are not preloaded, and a streaming task~\cite{zhao2026exponential,gulbahar2026exponential}. The exact loading circuits of larger runs grow as $2^n$, and Sec.~\ref{sec:sim_larger} simulates such runs for storage and query only. The evidence for each limit is documented in~\capsulesec{Sec.~\rdmDisc}.

\begin{table}[!t]
\centering
\caption{Operation costs.}
\label{tab:cost}
\footnotesize
\setlength{\tabcolsep}{2.8pt}
\renewcommand{\arraystretch}{1.02}
\begin{tabular}{|l|l|l|l|c|}
\hline
\multicolumn{2}{|l|}{} & \multicolumn{2}{c|}{Work (operations; CZ gates)} & Loads per \\ \cline{3-4}
\multicolumn{2}{|l|}{Receiver} & per load & per answer & answer \\ \hline
\multirow{4}{*}{Classical} & General, bare & $\Omega(m)$ & $\Omega(n)$ & $1$ \\ \cline{2-5}
 & General, heralded & $\Omega(\alpha m)$ & $\Omega(n)$ & $1/\alpha$ \\ \cline{2-5}
 & SPARC & $O(m2^n)$ & $O((m{+}n^2)2^n)$ & $1$ \\ \cline{2-5}
 & Product & $O(2^{m/\gfPqLoadBlocks}2^n)$ & $O(n^2 2^n)$ & $1$ \\ \hline
\multirow{2}{*}{Quantum} & Bare & $\Omega(2^n)$ & $O(n^2)$ & $1$ \\ \cline{2-5}
 & Heralded & $\Omega(2^n){+}4n{+}2$ & $O(n^2)$ & $1/\alpha$ \\ \hline
\end{tabular}\par\vspace{2pt}
\parbox{\columnwidth}{\scriptsize Heralded: the receiver may abort a load before the query and answers a share $\alpha$ of its loads. $\Omega(m)$, $\Omega(n)$: every load writes $m$ bits and every answer $n$ bits; $\Omega(\alpha m)$: the mean over the loads, of which only the accepted must write them. SPARC, product: the vector quantizers of Fig.~\ref{fig:graphfreq} ($\gfSparcLoadBases$ bases per section; $\gfPqLoadBlocks$ blocks of $2^{m/\gfPqLoadBlocks}$ codewords), their shared random numbers taken as given; near their memories for Runs~1,~2 (Sec.~\ref{sec:res_classical}) one SPARC load takes $\gfSparcLoadFFTs$ FFTs of length $D$ and one product load $2^{\gfPqLoadBitsMin}D$ to $2^{\gfPqLoadBitsMax}D$ products; heralded, both decide after a full load and keep these orders. Quantum: an exact load of general records~\cite[cf.\ p.~9]{kretschmer2025demonstrating}; the fixed layout of Sec.~\ref{sec:linecost} has $2\lfloor n^2/4\rfloor = \bobSkelCZTen$. $4n + 2$ (even $n$): the encoder and the decoder of the iceberg code of Runs~3,~4, $2n + 1$ CZ gates each ($\storCZCode$ together), before the readout of its two qubits.}
\end{table}

\looseness=-1 Practical challenges remain for late-graph receivers~\cite{gulbahar2026exponential} that exploit the memory advantage: fault-tolerant hardware, gate rates that keep up with the arriving records, and storage until the graph arrives. Table~\ref{tab:cost} lists the operation costs of the receivers. A classical load writes $m$ bits and an answer $n$ bits, the bounds $\Omega(m)$ and $\Omega(n)$. The SPARC load takes fast Fourier transforms (FFTs) over the $2^n$ records, their number growing with $m$: $O(m2^n)$. The product load compares each of $\gfPqLoadBlocks$ blocks with $2^{m/\gfPqLoadBlocks}$ codewords: $O(2^{m/\gfPqLoadBlocks}2^n)$. Both answers rebuild a vector of $2^n$ entries and transform it to the queried basis: $O((m+n^2)2^n)$ and $O(n^2 2^n)$. An exact quantum load of the $2^n$ amplitudes needs $\Omega(2^n)$ CZ gates (the runs use $\certCZState$, at a mean fidelity of $\nmCompileFidelity$), and an answer needs $O(n^2)$ ($\certCZBob$ on average; Sec.~\ref{sec:linecost}). The iceberg code adds $4n + 2$ CZ gates to every heralded quantum load. An aborted load gives no answer, so a heralded receiver, quantum or classical, takes $1/\alpha$ loads per answer on average. A classical memory could answer further queries about the same records, whereas our measurement uses up the register. Gates and arithmetic operations are different units, and the model leaves classical work free, so the table supports no claim about speed. Section~\ref{sec:conc} summarizes the results under these limits.

\section{Conclusion}\label{sec:conc}

\looseness=-1 We modeled store-and-query problems as one-way communication and proved a memory bound for classical protocols that may abort, with circuit bounds for stabilizer measurements on a qubit line. A calibration-based noise model deviates from the measured mean scores by $\nmScoreRms\%$ (root mean square). A simulated heralded $20$-qubit register would certify $\nmLoadingBitsHOneXX$, $\nmFidBitsMidHOneXX$, and $\nmFidBitsLowHOneXX$ bits after $\nmBlockUs\,\mu\mathrm{s}$ at assumed loading fidelities $1$, $\nmFidMid$, and $\nmFidLow$, with the loading not simulated. We experimentally certified, under trusted isolation, $\certBits$ and $\certIIBits$ bits against $\certQubits$ qubits without storage. Two heralded runs certified $\storHerBits$ and $\storIIHerBits$ bits after storage, only the second above its $\storRegisterQubits$ stored qubits. All four certificates hold up to the loopholes of Secs.~\ref{sec:res_t0} and~\ref{sec:res_storage}. The proposed design and its experimental verification point toward exponentially larger memory advantages for receivers in massive communication networks. Practical challenges remain for such receivers: fault-tolerant hardware, gate rates, the loading of the records, and storage times far beyond microseconds.

\appendix[How a Certificate Is Computed]
This appendix states the bound $B$ that the runs use in Corollary~\ref{cor:bits}, their statistical rule, Run~1 as an example, and a sharper constant that the runs do not use. The tail bound~\eqref{eq:tailbound} of Assumption~\ref{assump:tail} holds in Corollary~\ref{cor:haar_herald}, for the Gaussian vector $|g\rangle$ and uniformly random Clifford unitaries $U_y$, with a tail function $p_{\mathrm{tail},\zeta}$ for every $\zeta > 1$~\cite[Eq.~(S7)]{kretschmer2025demonstrating}. Its constants are $A_{\mathrm{KGD}}^2 := 2/(2^n+1)$~\cite[Lemma~9]{kretschmer2025demonstrating}, the least operator-norm bound of~\cite[Lemma~11]{kretschmer2025demonstrating} over its integer parameter~$\ell$, and, with Euler's number $e$, two functions of $\zeta$:
\begin{gather}
  B_{\mathrm{KGD}} := \min_{\ell \ge 2}\,\biggl(\,\prod_{i=0}^{\ell-2}\frac{2^i+1}{2^n+2^i}\biggr)^{\!1/\ell}, \label{eq:app_opnorm}\\
  \gamma := \frac{\zeta e^{1/\zeta}}{\zeta+1} + \frac{2}{e(\zeta^3-\zeta)} - 1, \qquad \lambda := \frac{\gamma A_{\mathrm{KGD}}^2}{B_{\mathrm{KGD}}^2}. \label{eq:app_gamma}
\end{gather}
The function is $1$ for $u < 0$ and, with $u_\zeta := 2\zeta\lambda B_{\mathrm{KGD}}$,
\begin{equation}\label{eq:app_tail}
  p_{\mathrm{tail},\zeta}(u) := \begin{cases}
    \exp\bigl(-\lambda u^2/u_\zeta^2\bigr), & 0 \le u \le u_\zeta,\\
    \exp\bigl(\lambda - 2\lambda u/u_\zeta\bigr), & u > u_\zeta.
  \end{cases}
\end{equation}
The bound of the runs is, for $\xi \ge 0$, an infimum of brackets of~\eqref{eq:phi} at $K = 2^\xi$, which Theorem~\ref{thm:herald} admits:
\begin{equation}\label{eq:app_bound}
  B(\xi) := \inf_{\zeta > 1}\biggl[t_\zeta + 2^\xi\! \int_{t_\zeta}^{\infty}\! p_{\mathrm{tail},\zeta}(u)\,\mathrm{d}u\biggr],
\end{equation}
where each threshold $t_\zeta \ge 0$ solves $2^\xi p_{\mathrm{tail},\zeta}(t_\zeta) = 1$~\cite[cf.~Lemma~2]{kretschmer2025demonstrating}. Their $a$, $t^*$, $A$, $B$, and $\min_{a>1}\varepsilon(m,a)$ are our $\zeta$, $t_\zeta$, $A_{\mathrm{KGD}}$, $B_{\mathrm{KGD}}$, and $B(m)$~\cite[App.~G]{kretschmer2025demonstrating}.

\looseness=-1 \emph{Rule.} A bare arm is read by the rule of Runs~1 and~2 (Sec.~\ref{sec:results}), with $\alpha = 1$. A heralded arm pairs its lowered score $\varepsilon_{\mathrm{LCB}}$ with $\alpha_{\mathrm{LCB}}$, the exact binomial (Clopper--Pearson) lower bound on its acceptance probability for independent trials. Each of the two bounds is set at the nominal one-sided level $\storHalfLevel$, half that of $\certZ$~SEs \capsulesec{Secs.~\textcolor{blue}{R2} and~\textcolor{blue}{R3}}. Corollary~\ref{cor:bits} then gives $m_{\mathrm{LB}}^{\mathrm{c}}(\varepsilon_{\mathrm{LCB}}) - \log_2(1/\alpha_{\mathrm{LCB}})$ bits before rounding up (Table~\ref{tab:compare}).

\looseness=-1 \emph{Run~1.} The register has $n = \certQubits$ qubits, where $B_{\mathrm{KGD}} = \kgdOpNorm$ at $\ell = \kgdMomentOrder$ in~\eqref{eq:app_opnorm}, and the run has $\varepsilon = \certEps$. The infimum~\eqref{eq:app_bound} at $\xi = \certBits$ is attained at $\zeta = \certZetaOpt$, where $\lambda = \certLambdaOpt < \xi\ln 2$ and the bracket equals $\zeta B_{\mathrm{KGD}}(\xi\ln 2 + \lambda + 1) = \varepsilon$~\cite[cf.\ Eq.~(S10)]{kretschmer2025demonstrating}. Run~1 therefore has $m_{\mathrm{LB}}^{\mathrm{c}}(\varepsilon) = \certBits$ and $m_{\mathrm{cert}} = \certBitsCeil$, the values of Sec.~\ref{sec:res_t0}.

\looseness=-1 \emph{A sharper constant.} The tail bound~\eqref{eq:tailbound} also holds with the function~\eqref{eq:app_tail} when $\gamma' := -1/\zeta - \ln(1 - 1/\zeta)$ replaces $\gamma$ in~\eqref{eq:app_gamma}, and $\gamma' < \gamma$ for every $\zeta > 1$ \capsulesec{Sec.~\textcolor{blue}{P11}}. The proof uses the exact moment generating function of an exponential variable. The same data would certify $\sharpBitsI$ and $\sharpBitsII$ bits in Runs~1 and~2 with $\gamma'$. The bare and heralded arms would certify $\sharpBitsIIIb$ and $\sharpBitsIIIh$ bits in Run~3 and $\sharpBitsIVb$ and $\sharpBitsIVh$ bits in Run~4. The certificates of this article use the constant $\gamma$ of~\eqref{eq:app_gamma}, fixed before the data.

\section*{Acknowledgment}
The author acknowledges the use of IBM Quantum Credits for the experiments. The views expressed are those of the author and do not reflect the official policy or position of IBM or the IBM Quantum team. Part of the numerical work ran on the TRUBA resources of the T\"{U}B\.{I}TAK ULAKB\.{I}M High Performance and Grid Computing Center.

The author conceived the study, designed the methods, conducted the experiments and formal analysis, developed the software, validated the results, and wrote and revised the manuscript. He supervised the AI-assisted work on the code and formalizations. During the preparation of this manuscript and in the research it reports, the author used Claude, Gemini, and OpenAI models and the \texttt{lean-lsp} tools to support drafts of proofs, simulation, hardware control, and drafting of the text. The author reviewed, validated and critically assessed all AI-assisted outputs and takes full responsibility for the content of the manuscript.

\section*{Data and Code Availability Statement}
The experimental data and the reproducibility capsule are deposited on Zenodo~\capsulecite{}. The capsule contains the code used to generate every reported number, table, and figure, and the Lean~4 project with the proofs. The capsule guide documents the code and data. Its later sections and the proofs document give the theoretical derivations, the experimental setup and its implementation details, calibration procedures, run conditions, finite-sample checks, and the Lean~4 verification of every theorem, lemma, proposition, and corollary with the differences of each statement \capsulesec{Secs.~\textcolor{blue}{P1}, \textcolor{blue}{P2}, \textcolor{blue}{P4}, and~\textcolor{blue}{R9}--\textcolor{blue}{R12}}.

\nocite{gulbahar2026capsule}

\end{document}